\documentclass[aps,prl,twocolumn,superscriptaddress]{revtex4-2}
\usepackage[english]{babel}
\usepackage{gensymb}
\usepackage{graphicx}
\usepackage{amsmath, amssymb}
\usepackage{physics}
\usepackage{caption}
\usepackage{subcaption}
\usepackage{xcolor}
\usepackage{url}
\usepackage{svg}
\usepackage{cases}
\usepackage{tabularx}
\usepackage{tikz}
\usepackage{tikz-3dplot}
\usepackage{overpic}
\usetikzlibrary{angles, arrows.meta, calc, quotes}
\usepackage{amsmath}
\usetikzlibrary{positioning}
\usepackage{ragged2e}
\usetikzlibrary{decorations.pathreplacing}
\tdplotsetmaincoords{70}{110} 
\usepackage{hyperref}

\begin{document}

\title{Robust Spatially Entangled Photons from Sub-wavelength Cooperative Emission}

\begin{abstract}
Cooperative emission can serve as an elegant way to generate path-entangled photon pairs. 
The finely structured interference pattern for widely separated emitters gives rise to a trade-off between state fidelity and counts, whereas we find that, surprisingly, closely spaced emitters in the fully superradiant regime do not necessarily emit entangled photons. By contrast, measurement-induced cooperativity for emitters at sub-wavelength separations offers significant opportunities.
Exploring this interference landscape based on emitter and detector geometry, we here demonstrate how to  generate robust two-photon states entangled in both path and photon arrival times. 
Our work establishes the modality and parameters necessary to realise a bright solid-state entangled photon source that maximises both state fidelity and coincidence counts.
\end{abstract}

    \author{Priyankar Banerjee}
    \email{pb2049@hw.ac.uk}
    \affiliation{SUPA, Institute of Photonics and Quantum Sciences, Heriot-Watt University, Edinburgh EH14 4AS, Scotland, United Kingdom}
    \author{Moritz Cygorek}
    \affiliation{Condensed Matter Theory, Department of Physics, TU Dortmund, 44221 Dortmund, Germany}
    \author{Julian Wiercinski}
    \affiliation{SUPA, Institute of Photonics and Quantum Sciences, Heriot-Watt University, Edinburgh EH14 4AS, Scotland, United Kingdom}
    \author{Adam Burgess}
    \affiliation{SUPA, Institute of Photonics and Quantum Sciences, Heriot-Watt University, Edinburgh EH14 4AS, Scotland, United Kingdom}
    \author{Erik M. Gauger}
    \affiliation{SUPA, Institute of Photonics and Quantum Sciences, Heriot-Watt University, Edinburgh EH14 4AS, Scotland, United Kingdom}

\maketitle

\textit{Introduction}---
Generating highly entangled multi-photon states underpins advancements in quantum metrology \cite{PhysRevLett.107.083601, Giovannetti2011Advances, PhysRevLett.109.233603}, communication \cite{Yin2012Quantum, doi:10.1126/science.aan3211, Liao2017Satellite}, and information processing \cite{Debnath2016Demonstration, doi:10.1126/science.abe8770, 10.1063/1.5115814}.
An elegant paradigm is photonic path-entanglement, for which spontaneous parametric down-conversion (SPDC) has traditionally served as the workhorse \cite{PhysRevLett.62.2209, PhysRevLett.64.2495, PhysRevLett.75.4337} but is constrained by its probabilistic nature \cite{PhysRevLett.25.84, PhysRevA.61.042304}.
Path-entangled NOON states can also be generated by interference of indistinguishable photons from independent sources using linear optics and filters, whether from (heralded) SPDC crystals or other single-photon emitters \cite{PhysRevLett.71.4287, PhysRevLett.78.3031, PhysRevLett.96.240502, PhysRevA.46.2229, PhysRevA.65.030101, PhysRevLett.99.053602, PhysRevLett.88.147901, PhysRevLett.99.193602, doi:10.1126/science.1167182, PhysRevA.107.033714}.
Alternatively, embedding single-photon emitters into one-dimensional waveguides \cite{doi:10.1126/science.ade9324, Huang2025-xp} can efficiently channel light modes to generate path-entangled photonic states \cite{PhysRevResearch.6.L032017}.
In this case, a precise relative phase between the emission paths and the one-dimensional geometry is required, which in turn ties the phase condition to the inter-emitter separation. 
Hence, the state fidelity in these architectures requires deterministic nanoscale positioning of the emitters to control the relative optical phase \cite{henke2026directional, OHara2026Site}.

By contrast, free-space setups \cite{PhysRevA.64.063801, PhysRevA.65.053826, PhysRevA.80.022308} harvest path-entanglement from independent emitters by positioning point-like detectors at the far-field interference maxima, where the distinguishing \textit{which-path} information is erased \cite{Wiegner:11, WIEGNER20103405}.
Importantly, the far-field interference fringes of moderately to widely separated quantum emitters are highly localised \cite{doi:10.1126/science.1176695}. 
Hence, extracting pure path-entangled photon pairs requires an experimental setup to feature effectively point-like detectors to avoid the spatial phase averaging associated with capturing multiple emission paths, whereas increasing the number of detectable photons in a practical device necessitates collecting emission over a finite detector aperture. Thus, it may seem as if there exists an inherent trade-off between brightness and quality.

In this Letter, we revisit this scenario to establish the specific geometry and conditions under which two quantum emitters can generate path-entangled photons that are robust against both aperture-induced phase averaging and decoherence.
We show that whilst superradiant emitter entanglement does not directly translate to photonic path-entanglement, specific sub-wavelength separation of emitters can give rise to it. A detailed exploration of this phenomenon shows promise for the development of a new type of bright entangled photon source that is  broadly applicable to diverse condensed-matter platforms.
A key ingredient in this approach is significantly broadened far-field interference lobes in the sub-wavelength emitter separation regime, which arise due to the inverse relationship between the emitter separation and the fringe width \cite{doi:10.1126/science.1176695}. 
Thus, accepting photon counts from a sizeable solid angle is compatible with predominantly sampling from the central maxima of the emission lobes. 
Furthermore, while we focus on an antipodal detector configuration, the underlying interference condition that we identify can indeed be satisfied for any arbitrary inter-emitter separation by tuning the far-field detector positions.
We demonstrate that a finite timing-gate also optimises the absolute photon yield against dephasing-induced loss of state-fidelity.
Finally, we benchmark the viability of the architecture by comparing the distillable entanglement rates of diverse condensed-matter platforms against the standard operating range of probabilistic parametric down-conversion sources.

\emph{Model}---
\begin{figure*}[t!]
    \centering
    \includegraphics[width=\textwidth]{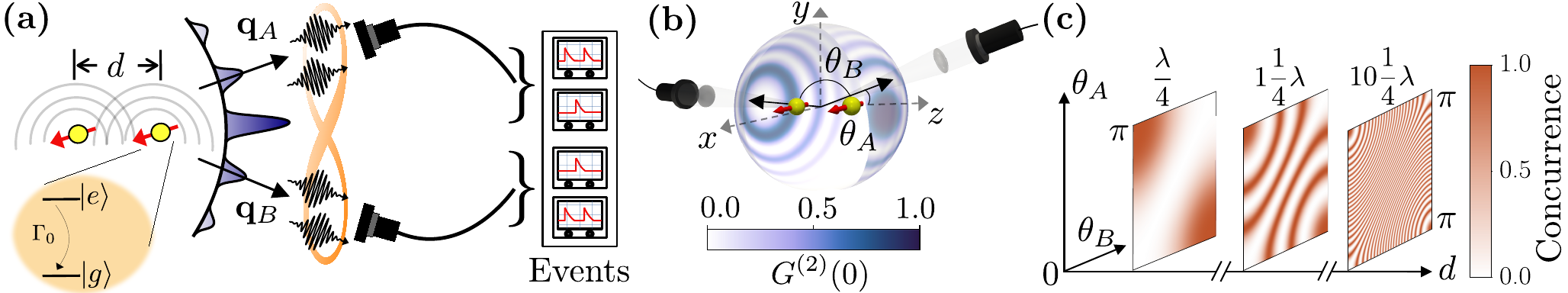}
    \caption{\justifying Free-space two-photon interference and spatial entanglement. (a) Schematic of the setup comprising two emitters separated by a distance $d$, with far-field emission collected along wavevectors $\boldsymbol{q}_A$ and $\boldsymbol{q}_B$. (b) Diagram of the three-dimensional spatial distribution of the cross-coincidences at zero time-delay $G^{(2)}(0)$. (c) Two-photon concurrence evaluated across the detector polar angles $\theta_A$ and $\theta_B$ for specific inter-emitter separations $d = \frac{\lambda}{4}$, $1\frac{1}{4}\lambda$, and $10\frac{1}{4}\lambda$.}
    \label{fig:setup}
\end{figure*}
We consider a pair of two-level emitters separated by a distance $d$ along the $z$-axis, symmetrically positioned at $\pm \boldsymbol{d}/2$. 
Each emitter is coupled to a shared continuum of optical modes, with transition dipoles aligned parallel to each other and, without loss of generality, oriented along the $x$-axis [see Fig.~\ref{fig:setup}].
When the two emitters are initialised in the doubly excited state $\ket{e_1 e_2}$ at $t = 0$, they deterministically relax by emitting two photons, where far-field point-like detection along wave vectors $\boldsymbol{q}_{\mu}$ and $\boldsymbol{q}_{\nu}$ at times $t_1$ and $t_2 = t_1 + \tau$ projects the two-photon wavefunction onto a discrete bipartite state \cite{ch7l-8ftw} (see Supplemental Material (SM)~\cite{SM}).
The corresponding photonic annihilation operator $a_{\boldsymbol{q}_\mu}$ is directly proportional to the effective emitter lowering operator $\sigma_{\boldsymbol{q}_\mu}^{-} = \left(e^{-i\boldsymbol{q}_\mu \cdot \boldsymbol{d}/2}\sigma_{1}^{-} + e^{i\boldsymbol{q}_\mu \cdot \boldsymbol{d}/2}\sigma_{2}^{-}\right)/\sqrt{2}$ \cite{PhysRevA.107.023718, 10.1063/5.0281761}.

Experimentally validating the path-entanglement of the post-selected state can be achieved by measuring its second-order coherence in a Hanbury Brown-Twiss (HBT) coincidence experiment~\cite{Brown01071954}.
Since standard time-correlated photon counting measures only the delay $\tau$ between successive detections, we integrate over the early detection time $t_1$ to obtain the delay-dependent photon coincidence $\overline{G}_{\mu, \nu, \mu', \nu'}^{(2)}(\tau) = \int_0^\infty dt_1 \langle \sigma_{\boldsymbol{q}_{\mu'}}^+(t_1) \sigma_{\boldsymbol{q}_{\nu'}}^+(t_1 + \tau) \sigma_{\boldsymbol{q}_\nu}^-(t_1 + \tau) \sigma_{\boldsymbol{q}_\mu}^-(t_1) \rangle$ 
for $\mu, \nu, \mu', \nu' \in \{A, B\}$ (see Fig.~\ref{fig:setup} and SM~\cite{SM}).
The elements of the normalised two-photon density matrix map directly to these integrated coincidences \cite{PhysRevB.74.235310, PhysRevA.110.063709}, such that $\overline{\rho}_{(\boldsymbol{q}_\mu, \boldsymbol{q}_\nu), (\boldsymbol{q}_{\mu'}, \boldsymbol{q}_{\nu'})}(\tau) = \overline{G}^{(2)}_{\mu, \nu, \mu', \nu'}(\tau) / \sum_{\mu,\nu}\overline{G}^{(2)}_{\mu,\nu,\mu,\nu}$ (see SM~\cite{SM}). 
The cross-coincidences and off-diagonal coherence terms depend on both the geometric interference phases and the underlying temporal dynamics of the two-photon cascade.

\emph{Static interference condition}---
To isolate the spatial contribution, we first evaluate the cross-coincidence in the zero time-delay limit ($\tau \rightarrow 0$), where two-photon entanglement is governed entirely by the spatial phase of their interfering paths.
The cross-coincidence probability is proportional to $\frac{1}{2}[1+\cos((\boldsymbol{q}_{A}-\boldsymbol{q}_{B})\cdot\boldsymbol{d})]$ 
(see SM~\cite{SM}) and vanishes only when $(\boldsymbol{q}_{A}-\boldsymbol{q}_{B})\cdot\boldsymbol{d} = (2n+1)\pi$. 

\begin{figure}[t!]
    \centering
    \includegraphics[width=\columnwidth]{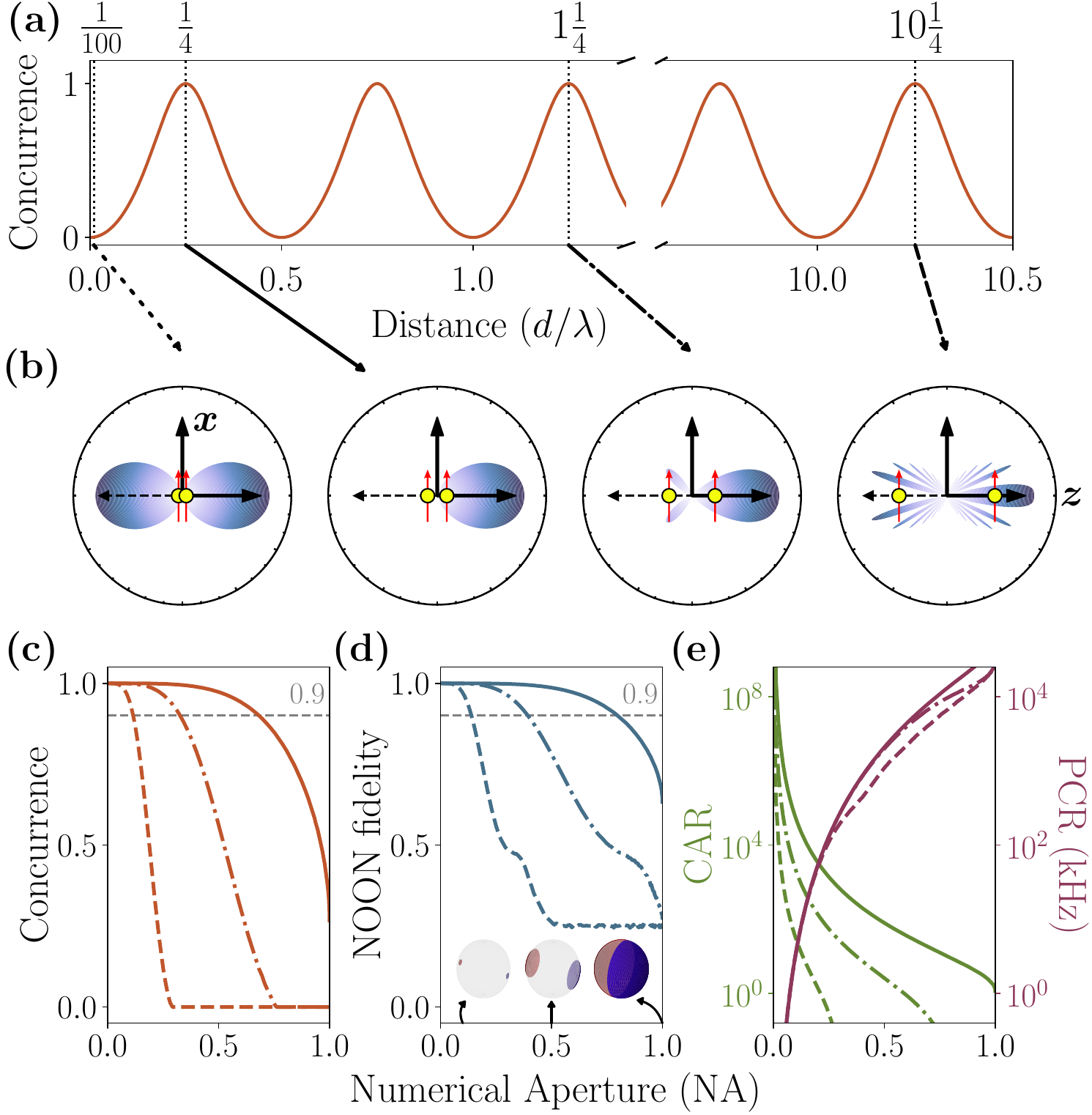}
    \caption{\justifying Spatial entanglement and aperture-induced
phase averaging in the zero time-delay limit $(\tau \to 0)$. (a) Concurrence $\mathcal{C}$ for point-like detectors positioned antipodally exhibits a periodic dependence on the inter-emitter distance $d$. (b) Spatial distributions of $G^{(2)}(0)$ conditioned on detecting the first photon along the $\boldsymbol{z}$ direction, evaluated at the specified distances. (c)--(e) Concurrence, NOON state fidelity $\mathcal{F}$, Coincidence-to-Accidental Ratio (CAR), and Photon Coincidence Rate (PCR) as a function of the detector Numerical Aperture (NA). The line styles in (c)--(e) correspond to the designated inter-emitter distances $d$, defined by the patterned arrows mapping points in (a) to the respective distributions in (b).}
    \label{fig:spatial_aperture}
\end{figure}

For idealised point detectors positioned antipodally ($\boldsymbol{q}_{A}=-\boldsymbol{q}_{B}$) along the inter-emitter axis, the interference phase condition depends solely on the emitter separation.
The concurrence --- which quantifies the degree of bipartite entanglement \cite{PhysRevLett.80.2245} --- of the biphoton state at the interference maxima exhibits a periodic dependence on the inter-emitter distance [see Fig.~\ref{fig:spatial_aperture}(a)], yielding a $\ket{\Phi^{+}}$ Bell state only at $d = (2n+1)\lambda/4$, where $n$ is an integer (see SM~\cite{SM}).

Detecting an early photon along a path $\boldsymbol{q}_{\mu}$ constitutes a decay channel from the emitter doubly excited state, projecting the emitters into the single-excitation state $|\psi_{\boldsymbol{q}_{\mu}}\rangle = \sigma_{\boldsymbol{q}_{\mu}}^- |e_1 e_2\rangle = \left(e^{i\boldsymbol{q}_{\mu} \cdot \boldsymbol{d}/2} |e_{1} g_{2}\rangle + e^{-i\boldsymbol{q}_{\mu} \cdot \boldsymbol{d}/2} |g_{1} e_{2}\rangle\right)/\sqrt{2}$, where $|g_j\rangle$ and $|e_j\rangle$ denote the respective ground and excited states of the $j$-th emitter \cite{10.1063/5.0281761}. 
Fig.~\ref{fig:spatial_aperture}(b) shows the conditional radiation patterns $G^{(2)}_{\boldsymbol{z}, \boldsymbol{q}_{B}}$ for various inter-emitter separations which changes the path dependent conditional state $|\psi_{\boldsymbol{q}_{\mu}}\rangle$.
In the superradiant limit ($d \ll \lambda$), $\boldsymbol{q}_{\mu}\cdot \boldsymbol{d} \to 0$ and the first detection projects the emitters onto the maximally entangled symmetric Dicke state $\left(|e_{1} g_{2}\rangle + |g_{1} e_{2}\rangle\right)/\sqrt{2}$.
The resulting photon coincidence pattern is isotropic, meaning the detection events are uncorrelated, yielding zero path-entanglement.
Closely spaced emitters satisfying the phase condition ($d = \frac{\lambda}{4}$) maintain significantly broad spatial lobes. 
For widely separated emitters ($d = 1\frac{1}{4}\lambda, 10\frac{1}{4}\lambda$), on the other hand, the interference lobes become more and more localised.
For realistic detectors with finite numerical apertures (NA), the robustness of the entanglement against spatial phase averaging is governed by the geometric width of the conditional radiation lobes [Fig.~\ref{fig:spatial_aperture}(b)]. 
In the simultaneous detection ($\tau \to 0$) limit, satisfying the phase condition reduces the bipartite state to a two-photon NOON state (see SM~\cite{SM}), whose fidelity and concurrence remain high at $d = \frac{\lambda}{4}$ even for large NAs [Figs.~\ref{fig:spatial_aperture}(c)--(d)].
Conversely, for widely separated emitters, finite apertures capture secondary interference fringes, causing the concurrence to collapse even at narrow collection angles.

The effect of integrating over a large detector solid angle can also be observed by calculating the Coincidence-to-Accidental Ratio (CAR), comparing double-click probabilities ($G_{A,A}^{(2)}, G_{B,B}^{(2)}$) against accidental cross-coincidences ($G_{A,B}^{(2)}, G_{B,A}^{(2)}$), and the Photon Coincidence Rate (PCR), representing the total detected photon flux (see SM~\cite{SM}).
Expanding the collection aperture increases the PCR while monotonically decreasing the CAR, which remains most robust against solid-angle averaging at $d = \frac{\lambda}{4}$ [Fig.~\ref{fig:spatial_aperture}(e)].

\emph{Finite-delay dynamics}--- 
While the $\tau \to 0$ limit isolates the geometric phase condition, a realistic time-correlated coincidence measurement involves a finite delay $\tau > 0$ between successive photon detections. 
The intermediate state $|\psi_{\boldsymbol{q}_{\mu}}\rangle$ that depends on the direction of photon detection and inter-emitter separation can be decomposed into the symmetric bright ($\vert{}+\rangle$) and antisymmetric dark ($\vert{}-\rangle$) eigenstates, $|\pm\rangle = (|e_1 g_2\rangle \pm |g_1 e_2\rangle)/\sqrt{2}$ \cite{10.1063/5.0281761}, as $|\psi_{\boldsymbol{q}_\mu}\rangle = \cos\left(\frac{\boldsymbol{q}_\mu \cdot \boldsymbol{d}}{2}\right) |+\rangle + i \sin\left(\frac{\boldsymbol{q}_\mu \cdot \boldsymbol{d}}{2}\right) |-\rangle$.
The system subsequently evolves over its lifetime $\tau_{L}$ under the influence of a coherent dipole splitting $(J)$ and dissipative coupling $(\Gamma_{12})$ mediated by the shared electromagnetic environment. 
For parallel dipoles perpendicular to the separation vector, $J = \frac{3\Gamma_0}{2} \left( -\frac{\cos(q_0 d)}{q_0 d} + \frac{\sin(q_0 d)}{(q_0 d)^2} + \frac{\cos(q_0 d)}{(q_0 d)^3} \right)$ and $\Gamma_{12} = \frac{3\Gamma_0}{2} \left( \frac{\sin(q_0 d)}{q_0 d} + \frac{\cos(q_0 d)}{(q_0 d)^2} - \frac{\sin(q_0 d)}{(q_0 d)^3} \right)$. 
Here, $q_0 = \omega_0/c$ is the wave number and $\Gamma_0 = 1 / \tau_L$ is the spontaneous emission rate of an isolated emitter.
In the sub-wavelength regime, collective effects dominate: the bright state component decays at an enhanced collective rate ($\Gamma_+ = \Gamma_0 + \Gamma_{12}$), whereas the dark state component decays at a suppressed rate ($\Gamma_- = \Gamma_0 - \Gamma_{12}$) and dominates the emission at long delay times ($\tau \gg \tau_L$) \cite{FICEK2002369}.
On the other hand, for independent emitters ($d \gg \lambda$), these couplings vanish ($\Gamma_{12} \to 0, J \to 0$), reducing the collective rates to the individual spontaneous decay rate ($\Gamma_\pm \to \Gamma_0$).

We model the non-unitary temporal dynamics with a Bloch-Redfield master equation, along with a phenomenological pure dephasing rate $\gamma_{d}$ (see SM~\cite{SM}), which suppresses the off-diagonal coherences of the instantaneous two-photon density matrix $\overline{\rho}(\tau)$ over the delay $\tau$.
While purely radiative models predict infinitely long-lived entanglement for independent emitters \cite{WIEGNER20103405, PhysRevLett.99.193602,FICEK2002369}, environmental noise causes it to vanish in finite time \cite{PhysRevLett.93.140404}.

A practical device uses detectors with finite NA, which induce spatial phase averaging over the collection solid angle $\Omega$, and simultaneously integrates over a finite ``timing-gate'' of width $w$ to build up a statistically significant coincidence histogram rather than post-selecting for a single delay time $\tau$.
Accepting all photon pairs with detection delays in the interval $[\tau_{g}(\Omega), \tau_{g}(\Omega) + w]$ \cite{PhysRevLett.101.170501}, we define the spatio-temporally averaged two-photon density matrix $\overline{\overline{\rho}}(\Omega, w)$ from the gate-integrated correlation function $\overline{\overline{G}}_{\mu, \nu, \mu', \nu'}^{(2)}(\Omega, w) = \int_{\Omega} d\Omega \int_{\tau_g(\Omega)}^{\tau_g(\Omega)+w} d\tau  \overline{G}_{\mu, \nu, \mu', \nu'}^{(2)}(\tau)$, where $\mu, \nu, \mu', \nu' \in \{A, B\}$ denote the mean detector paths, $\int_\Omega d\Omega$ integrates over the finite detector solid angles, and global normalisation ensures $\text{Tr}[\overline{\overline{\rho}}(\Omega, w)] = 1$.
Because aperture integration averages the density matrix across collected modes into $\overline{\rho}(\Omega,\tau)$, we choose the gate start $\tau_g(\Omega)$ to coincide with the maximum of its concurrence $\overline{\mathcal{C}}(\Omega, \tau)$.

\begin{figure}[h!]
    \centering
    \includegraphics[width=\columnwidth]{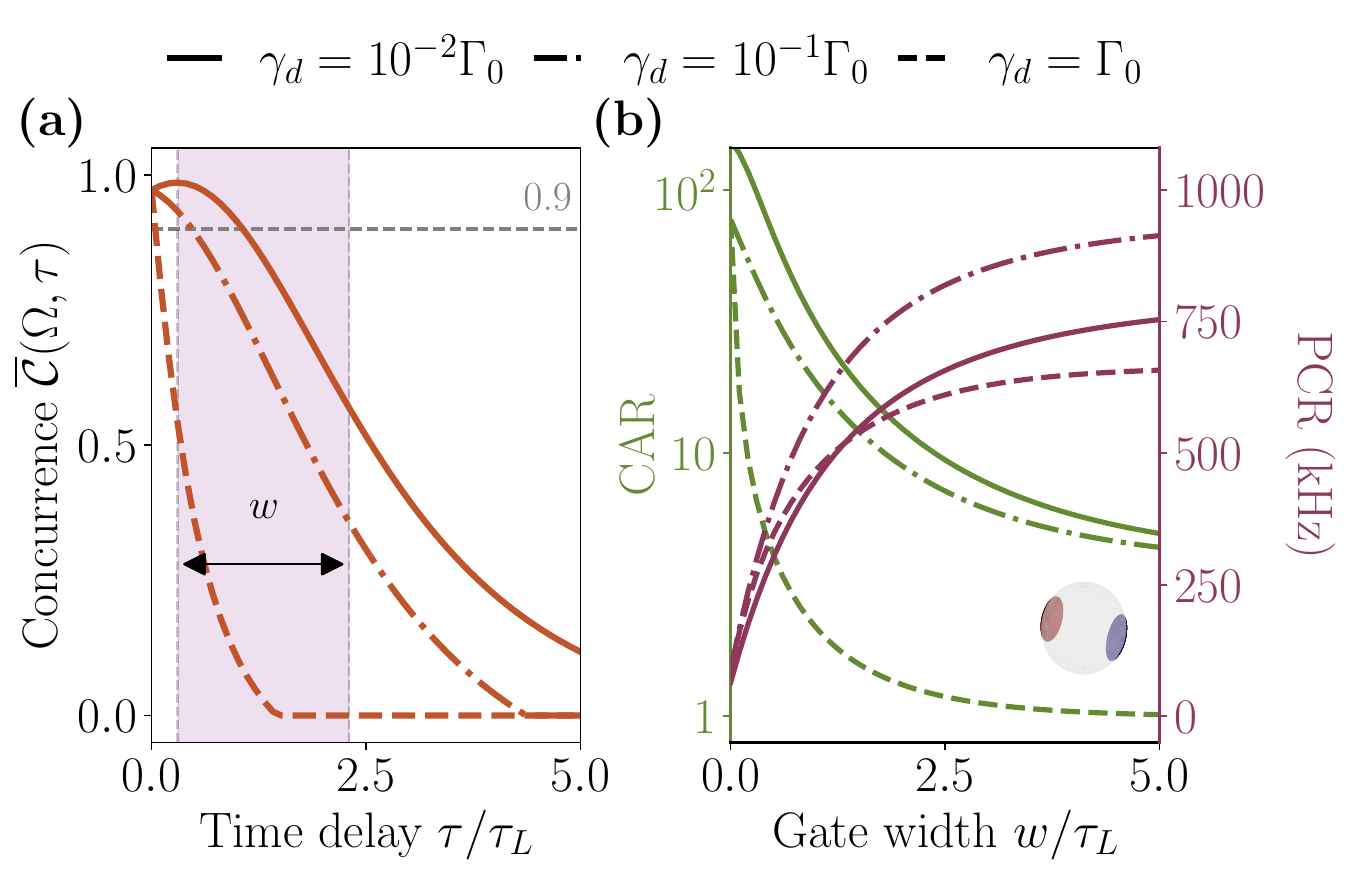}
    \caption{\justifying Spatio-temporal dynamics of two-photon path-entanglement for an inter-emitter separation of $d = \frac{\lambda}{4}$ evaluated at a fixed numerical aperture of $\text{NA} = 0.5$ (detector half-angle $30 \degree$).
    (a) Instantaneous two-photon concurrence $\overline{\mathcal{C}}(\Omega, \tau)$ as a function of the normalised delay time $\tau/\tau_L$ for varying dephasing rates $\gamma_d$, where spatial averaging reduces the initial value to $\approx 0.98$ and $\gamma_{d} = 10^{-2}\Gamma_{0}$ peaks at $0.99$.
    The shaded region defines a finite temporal coincidence gate $[\tau_{g}(\Omega), \tau_{g}(\Omega) + w]$ of width $w$ starting at the concurrence maximum $\tau_g(\Omega)$.
    (b) Coincidence-to-Accidental Ratio (CAR) and absolute Photon Coincidence Rate (PCR) plotted as a function of the temporal gate width $w/\tau_L$.}
    \label{fig:temporal_dynamics_antipodal}
\end{figure}

Fixing $\text{NA} = 0.5$ at an inter-emitter separation $d = \frac{\lambda}{4}$, we first investigate the time evolution of $\overline{\mathcal{C}}(\Omega, \tau)$ under different dephasing rates [Fig.~\ref{fig:temporal_dynamics_antipodal}(a)].
Spatial averaging over $\text{NA} = 0.5$ slightly reduces the initial concurrence at $\tau = 0$.
For low dephasing ($\gamma_{d} = 10^{-2}\Gamma_0$), $\overline{\mathcal{C}}(\Omega, \tau)$ exhibits a delayed maximum [solid line in Fig.~\ref{fig:temporal_dynamics_antipodal}(a)], whereas stronger dephasing rapidly degrades $\overline{\mathcal{C}}(\Omega, \tau)$ from its zero-delay value and restricts high-fidelity entanglement to early coincidence events.
Starting the finite integration window $w$ [shaded region in Fig.~\ref{fig:temporal_dynamics_antipodal}(a)] at $\tau_g(\Omega)$ maximises the initial CAR, while extending $w$ increases the PCR at the expense of incorporating decohered photons that lower the CAR [Fig.~\ref{fig:temporal_dynamics_antipodal}(b)].
For $\gamma_{d} = 10^{-2}\Gamma_0$, the total PCR is further reduced because the optimal gate opens at $\tau_g(\Omega) > 0$, missing the highest-probability coincidence events.

\textit{Discussion}--- A practical device utilising spatial interference from two quantum emitters inevitably faces a trade-off between the purity of the post-selected state and the coincidence counts, albeit of significantly reduced severity for emitters at sub-wavelength spacing. 
We can evaluate the viability of the free-space setup we have analysed here by benchmarking the entanglement generation rate across various condensed-matter platforms against the typical range of SPDC sources. 
We take the (rate of) distillable entanglement as a relevant quantity of interest. It quantifies the capacity to extract pure Bell pairs per coincidence event \cite{Mueller:24, PhysRevA.54.3824} and is bounded by the logarithmic negativity $E_N$ \cite{PhysRevLett.95.090503, Alshowkan:22, PhysRevA.65.032314, PhysRevLett.84.1611} from above and from below by the coherent information $E_I$ \cite{ 10.1098/rspa.2004.1372} of the spatio-temporally averaged density matrix $\overline{\overline{\rho}}(\Omega, w)$.
Fixing $\text{NA} = 0.5$ and applying a timing-gate $w$ (determined by each emitter's dephasing time) sets the PCR, such that the distillable entanglement rate is given by the product of the corresponding entanglement bound and the PCR (see SM~\cite{SM}).
We compare these time-gated rates against the ungated single-photon indistinguishability $\mathcal{I}_0 = \mathcal{F}_{\text{DW}}^2 \Gamma_0 / (\Gamma_0 + 2\gamma_d)$ \cite{iles2017phonon, PhysRevLett.124.153602, wang2019turning, PhysRevLett.104.123605}, where $\mathcal{F}_{\text{DW}}$ is the Debye-Waller factor.
In solid-state environments, coupling to local vibrations induces polaron formation and phonon sideband emission, which limits the initial concurrence to $\mathcal{F}_{\text{DW}}^2$, while pure dephasing $\gamma_d$ degrades both $\mathcal{I}_0$ and the distillable entanglement over the gated time-window (see SM~\cite{SM}).
 
\begin{figure}[h!]
    \centering
    \includegraphics[width=\columnwidth]{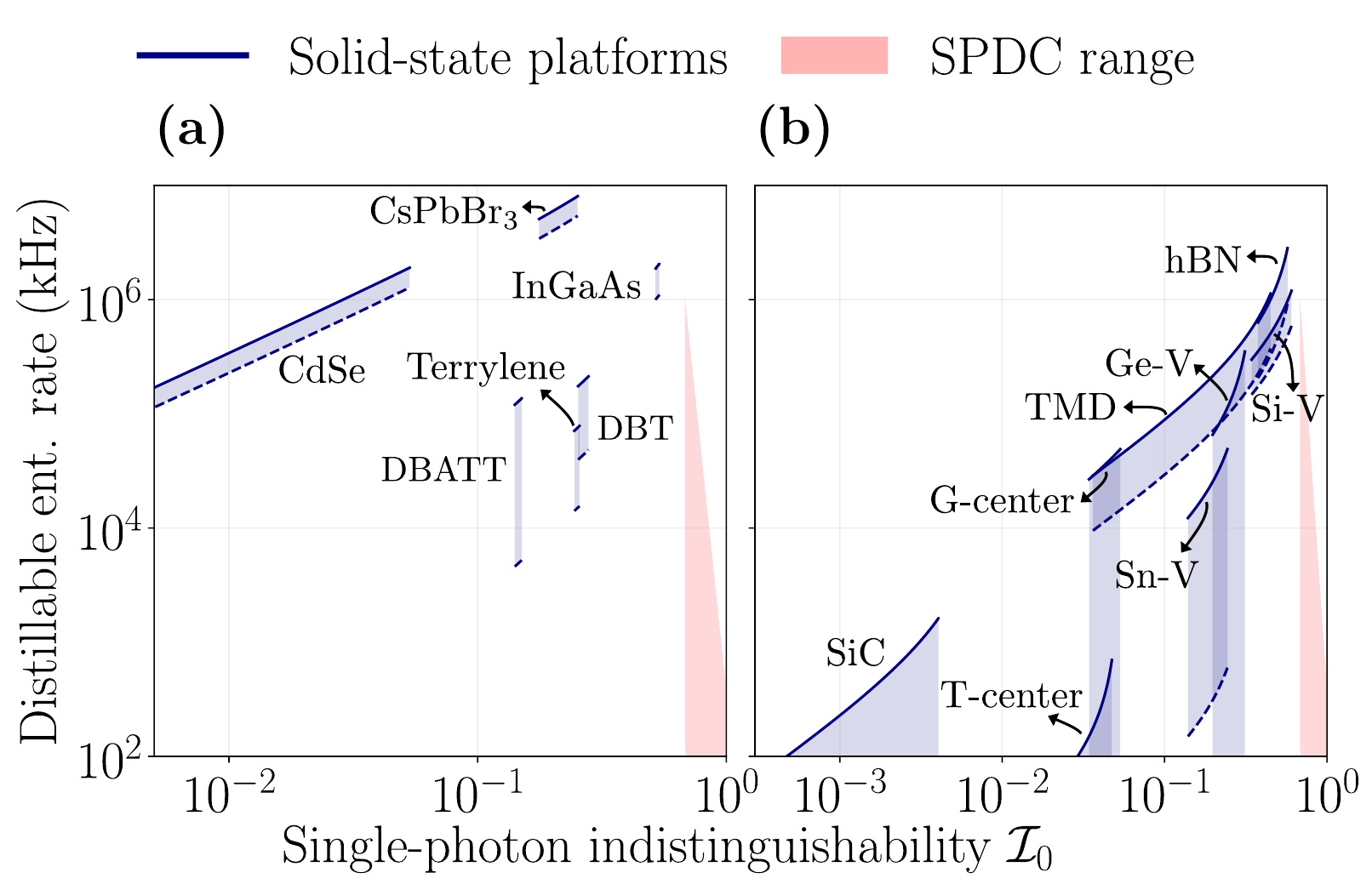}
    \caption{\justifying Distillable path-entanglement rate limits as a function of single-photon indistinguishability $\mathcal{I}_0$. The shaded intervals for the solid-state platforms denote the operational bounds, defined by the logarithmic negativity upper limit (solid navy lines) and the coherent information lower limit (dashed navy lines): label arrows originate from the upper limits. For visual clarity, the evaluated parameter space is divided into two panels: (a)  semiconductor quantum dots and molecular emitters, and (b) Evaluated parameter space for solid-state defect centres and two-dimensional materials. The operational region in both panels are plotted alongside the that of a standard SPDC source (red shaded region) \cite{Mueller:24}.}
    \label{fig:benchmarking}
\end{figure}

Among the evaluated platforms, semiconductor quantum dots (e.g., InGaAs, $\text{CsPbBr}_3$) exhibit the highest distillable entanglement rates ($>10^6$ kHz) [see Fig.~\ref{fig:benchmarking}(a)], due to their relatively low dephasing rate and high indistinguishability.
Conversely, colloidal quantum dots (e.g., CdSe) show a fundamental constraint: although a high $\mathcal{F}_{\text{DW}}$ yields a high distillable rate within an ultrafast timing-gate $w \ll \Gamma_0^{-1}$, a large dephasing rate ($\gamma_d \gg \Gamma_0$) results in high distinguishability  ($\mathcal{I}_0 < 10^{-1}$) which makes the extraction of Bell pairs difficult without a large overhead.
Molecular emitters serve as an intermediate regime due to broader phonon sidebands limiting photon indistinguishability.
Fig.~\ref{fig:benchmarking}(b) shows the performance of solid-state defect centres and two-dimensional materials.
Platforms with low $\mathcal{F}_{\text{DW}}$, such as T-center and SiC, show a large bounded interval between $E_N$ and $E_I$.
Increasing the distillable entanglement for these low-$\mathcal{I}_0$ platforms requires Purcell enhancement alongside cryogenic operation to minimise thermally induced pure dephasing $\gamma_d$. Furthermore, narrow-band spectral filtering of the zero-phonon line \cite{PhysRevB.89.035313, PhysRevLett.124.153602, PhysRevLett.114.193601} and pulsed excitation \cite{He2013On} can increase $\mathcal{I}_0$.
In contrast, while two-level emitters deterministically emit a single photon pair per excitation cycle, SPDC sources are constrained by the trade-off between single-photon purity and Poissonian multi-pair emission \cite{Mueller:24, doi:10.1126/sciadv.aaw8586}, keeping their distillable entanglement rate below the post-selected rates achievable by cooperative solid-state platforms (see SM~\cite{SM}).

Expanding the detector aperture and time-gating thus increases the absolute photon yield, but incorporates off-axis photon paths and decohered late-time emissions that drive the two-photon Bell state toward a mixed state.
Preserving state purity requires operating at the spatial interference maxima where \textit{which-way} information is erased and the two-photon cross-coincidence probability vanishes.
While relaxation into the dark-state can induce a delayed resurgence of concurrence \cite{FICEK2002369, PhysRevA.77.054301}, dephasing renders the  photons useless for resource state generation \cite{PhysRevA.82.063803, PhysRevB.63.155307, PhysRevLett.104.123605, PhysRevLett.124.153602, PhysRevLett.116.033601} (see SM~\cite{SM}). Our free-space architecture generates robust entanglement either by reducing the inter-emitter distance to broaden the spatial interference lobes against aperture-induced averaging, or by actively tuning the far-field detection angles as independent parameters to satisfy the phase condition for arbitrary emitter separations (see SM~\cite{SM}), thereby decoupling the required phase from the inter-emitter separation unlike in a waveguide.

When angular averaging over structured interference fringes populates the distinguishable, diagonal elements of the two-photon density matrix, state purity could be preserved by interfacing the free-space emission with structured photonic environments to restrict the collection of secondary fringes.
Specifically, coupling the far-field radiation into single-mode optical fibers \cite{PhysRevLett.104.123605}, or utilising spatial light modulators \cite{shaji2026scalable, doi:10.1126/sciadv.1501165, doi:10.1126/sciadv.1501054}, filters off-axis wavevectors to maintain a high concurrence.
Furthermore, a non-antipodal detector configuration allows restricting photon collection entirely to a single emission hemisphere (see SM~\cite{SM}), providing direct compatibility with planar semiconductor architectures and bottom-reflecting distributed Bragg reflectors to maximise directional extraction efficiency \cite{Somaschi2016Near, Zhai2022Quantum}.
Our proposal also permits the far-field spatial interference of photons emerging from distinct microcavities, leveraging Purcell-enhanced indistinguishability while avoiding light collection from multiple sides of the sample \cite{PhysRevB.89.035313, Li:18, PhysRevLett.114.193601, pollet2026near, Wang2019Towards}.
However, the finite dimensions of independent cavities enforce a larger inter-emitter separation that generates fine interference fringes, requiring narrow apertures or single-mode filtering to prevent phase averaging at the expense of the photon yield \cite{PhysRevLett.109.233603}.

\textit{Conclusion---} We have shown that interference from realistic single-photon emitters at sub-wavelength separations could generate distillable entanglement at rates exceeding those of conventional SPDC sources.
Interestingly, emission of path-entangled photons does not naturally occur in the deep superradiant limit ($d \ll \lambda$), relying on a finite emitter spacing with associated propagation phase difference. Quarter-wavelength emitter separation is particularly attractive configuration due to its broad far-field interference lobes that enable large collection angles and thus a low postselection cost.

For solid-state emitters subject to dephasing, applying a finite timing-gate increases the overall photon counts while excluding decohered late-time emission events. Benchmarking the architecture across diverse condensed-matter platforms reveals that the single-photon indistinguishability presents a major limiting factor in the rate of entanglement generation. Our work opens interesting avenues alongside recent experimental advances in free-space multi-emitter interference and spatial mode sorting \cite{shaji2026scalable}, with significant promise for new types of high-yield entangled light sources.

\textit{Acknowledgments}---
The authors are grateful to Niclas Westerberg for helpful discussions. 
P.B., A.B. and E.M.G. thank the Leverhulme Trust for support through Grant No. RPG-2022-335. A.B. and E.M.G. acknowledge funding from the Volkswagen Foundation
- 0200195. J.W. and E.M.G. acknowledge financial support from Horizon Europe Pathfinder Challenge Grant No. 101161312 APACE through Innovate UK Grant No. 10120741. M.C. is supported by the Return Program of the State of North Rhine-Westphalia.

\bibliography{ref_PRL}
\bibliographystyle{apsrev4-2}

\end{document}


\title{Supplemental Material: Robust Spatially Entangled Photons from Sub-wavelength Cooperative Emission}

    \author{Priyankar Banerjee}
    \email{pb2049@hw.ac.uk}
    \affiliation{SUPA, Institute of Photonics and Quantum Sciences, Heriot-Watt University, Edinburgh EH14 4AS, Scotland, United Kingdom}
    \author{Moritz Cygorek}
    \affiliation{Condensed Matter Theory, Department of Physics, TU Dortmund, 44221 Dortmund, Germany}
    \author{Julian Wiercinski}
    \affiliation{SUPA, Institute of Photonics and Quantum Sciences, Heriot-Watt University, Edinburgh EH14 4AS, Scotland, United Kingdom}
    \author{Adam Burgess}
    \affiliation{SUPA, Institute of Photonics and Quantum Sciences, Heriot-Watt University, Edinburgh EH14 4AS, Scotland, United Kingdom}
    \author{Erik M. Gauger}
    \affiliation{SUPA, Institute of Photonics and Quantum Sciences, Heriot-Watt University, Edinburgh EH14 4AS, Scotland, United Kingdom}
\maketitle

\setcounter{equation}{0}
\setcounter{figure}{0}
\setcounter{table}{0}
\setcounter{section}{0}
\setcounter{page}{1}

\renewcommand{\theequation}{S\arabic{equation}}
\renewcommand{\thefigure}{S\arabic{figure}}
\renewcommand{\thetable}{S\arabic{table}}
\renewcommand{\thesection}{S\arabic{section}}


\section{Creation of a bipartite two-photon state}
\label{app:state-def}
In the long-time limit $t \to \infty$, the transient single-excitation amplitudes completely vanish \cite{PhysRevA.10.1096, ch7l-8ftw}.
The resulting generic two-photon state in the frequency domain is given by
\begin{equation}
    |\Psi\rangle = \sum_{\mu, \nu \in \{A, B\}}\int_{0}^{\infty}d\omega\int_{0}^{\infty}d\omega' c_{\mu, \nu}(\omega, \omega') a^{\dagger}_{\boldsymbol{q}_\mu}(\omega)a^{\dagger}_{\boldsymbol{q}_\nu}(\omega')  |\text{vac}\rangle, 
\end{equation}
where the integrals over the frequencies $\omega = |\boldsymbol{q}|c$ and $\omega' = |\boldsymbol{q}'|c$ encompass the continuous emission spectrum, and we sum over the discrete emission paths.
$a^{\dagger}_{\boldsymbol{q}_\mu}(\omega)$ is the monochromatic creation operator and $c_{\mu, \nu}(\omega, \omega')$ the complex spectral amplitude of the wave packet, which satisfies the bosonic symmetry $c_{\mu, \nu}(\omega, \omega') = c_{\nu, \mu}(\omega', \omega)$.
By performing a Fourier transform, this same state (under a narrow-bandwidth approximation) can be expressed as a coherent superposition over many possible ``creation" times as
\begin{equation}
|\Psi\rangle = \sum_{\mu, \nu \in \{A, B\}}\int_{0}^{\infty}d t_{1} \int_{0}^{\infty}d t_{2} c_{\mu, \nu}(t_{1}, t_{2}) a^{\dagger}_{\boldsymbol{q}_\nu}(t_{2}) a^{\dagger}_{\boldsymbol{q}_\mu}(t_{1}) |\text{vac}\rangle,
\end{equation}
where the time domain amplitude is
\begin{equation}
    c_{\mu, \nu}(t_{1},t_{2})=\frac{1}{4\pi^{2}}\int_{0}^{\infty}d\omega\int_{0}^{\infty}d\omega^{\prime}e^{-i(\omega t_{1}+\omega^{\prime}t_{2})}c_{\mu, \nu}(\omega,\omega^{\prime}).
\end{equation}
Here, we have used the definition
\begin{equation}
    a_{\boldsymbol{q}_\mu}^{\dagger}(t) = \int_{-\infty}^{\infty} d\omega e^{i\omega t}a_{\boldsymbol{q}_\mu}^\dagger(\omega), \quad a_{\boldsymbol{q}_\mu}^{\dagger}(\omega) = \frac{1}{2\pi}\int_{-\infty}^{\infty} dt e^{-i\omega t}a_{\boldsymbol{q}_\mu}^\dagger(t),
\end{equation}
where $a^{\dagger}_{\boldsymbol{q}_\mu}(t_{1})$ creates a photon at time $t_{1}$ and emitted in the direction $\boldsymbol{q}_\mu$ and $a^{\dagger}_{\boldsymbol{q}_\nu}(t_{2})$ creates a photon at time $t_{2}$ in the direction $\boldsymbol{q}_\nu$.
Since, the creation operators commute ($[a^{\dagger}_{\boldsymbol{q}_\mu}(t_{1}), a^{\dagger}_{\boldsymbol{q}_\nu}(t_{2})] = 0$) and $c_{\mu, \nu}(t_{1}, t_{2}) = c_{\nu, \mu}(t_{2}, t_{1})$, there is a double counting of states. This allows us to enforce a strict time-ordering ($t_2 \ge t_1$) on the wavefunction, physically representing the sequential emission of the ``first'' and ``second'' photons in the cascade.
Defining $|(\boldsymbol{q}_\mu,t_{1}),(\boldsymbol{q}_\nu,t_{2})\rangle \equiv a^{\dagger}_{\boldsymbol{q}_\nu}(t_{2}) a^{\dagger}_{\boldsymbol{q}_\mu}(t_{1}) |\text{vac}\rangle$, the associated time-ordered two-photon density matrix for this system is thus,
\begin{equation}
    \rho = \sum_{\mu, \nu \in \{A, B\}}\sum_{\mu', \nu' \in \{A, B\}}\int_{0}^{\infty}dt_{1}\int_{t_{1}}^{\infty}dt_{2}\int_{0}^{\infty}dt_{1}^{\prime}\int_{t_{1}^{\prime}}^{\infty}dt_{2}^{\prime}\rho_{\mu\nu\mu'\nu'}(t_{1},t_{2};t_{1}^{\prime},t_{2}^{\prime})|(\boldsymbol{q}_\mu,t_{1}),(\boldsymbol{q}_\nu,t_{2})\rangle\langle(\boldsymbol{q}_{\mu'},t_{1}^{\prime}),(\boldsymbol{q}_{\nu'},t_{2}^{\prime})|,
\end{equation}
where the continuous matrix elements $\rho_{\mu\nu\mu'\nu'}(t_{1},t_{2};t_{1}^{\prime},t_{2}^{\prime}) = 4 c_{\mu,\nu}(t_{1}, t_{2}) c^*_{\mu',\nu'}(t_{1}^{\prime}, t_{2}^{\prime})$ encode the temporal correlations between the discrete spatial modes. 
Because the state exists as a continuous distribution over all possible paths and emission times $(\mathcal{H}_{\text{Path}} \otimes \mathcal{H}_{\text{Time}})^{\otimes 2}$, we post-select specific paths and arrival times in order to define a standard bipartite quantum state.


\section{Analytical Density Matrix at Zero-Delay Limit}
\label{app:analytical_dm}
To explicitly evaluate the two-photon correlations, we calculate the 16 elements of the two-photon density matrix using the second-order correlation operators $G^{(2)}(0)$. The results are summarised in Table \ref{tab:density_matrix}, which outlines terms under general detector configuration, as well as under antipodal detection.

Here, $\boldsymbol{q}_A = (\theta_{A}, \phi_{A})$ and $\boldsymbol{q}_{A'} = (\theta_{A'}, \phi_{A'})$ represent the paths of the early and late photons collected by detector $D_A$, while $\boldsymbol{q}_B = (\theta_{B}, \phi_{B})$ and $\boldsymbol{q}_{B'} = (\theta_{B'}, \phi_{B'})$ represent the corresponding modes for detector $D_B$, with $n_{ee}$ denoting the doubly excited emitter population.
The geometric intensity, polarisation-overlap, and phase interference terms for $i, j \in \{A, A', B, B'\}$ and $(k, l) \in \{(A, B), (A', B')\}$ are defined as
\begin{align}
\Lambda_i &= 3 + \cos(2\theta_i) - 2\cos(2\phi_i)\sin^2(\theta_i), \\
F(\boldsymbol{q}_k, \boldsymbol{q}_l) &= \sum_{p=1}^{2}\left(\hat{\boldsymbol{x}}\cdot\hat{\boldsymbol{e}}_{p,A}(\boldsymbol{q}_k)\right)\left(\hat{\boldsymbol{x}}\cdot\hat{\boldsymbol{e}}_{p,B}(\boldsymbol{q}_l)\right) \nonumber \\
&= \frac{1}{4}\Big[(1 + \cos\theta_k)(1 - \cos\theta_l) - (1 - \cos\theta_k)(1 - \cos\theta_l)\cos(2\phi_k) \nonumber \\
&\quad - (1 + \cos\theta_k)(1 + \cos\theta_l)\cos(2\phi_l) + (1 - \cos\theta_k)(1 + \cos\theta_l)\cos\big(2(\phi_k - \phi_l)\big)\Big], \\
\Phi(\boldsymbol{q}_i, \boldsymbol{q}_j) &= \cos\left[ \frac{\pi d}{\lambda}(\cos\theta_i - \cos\theta_j) \right],
\end{align}
where $\{\hat{\boldsymbol{e}}_{1,\alpha}, \hat{\boldsymbol{e}}_{2,\alpha}\}$ ($\alpha \in \{A, B\}$) denotes the parallel-transported transverse polarisation basis of each collection cone.
For the antipodal detector configuration, where $\theta_{B} = \pi - \theta_{A}$, $\phi_{B} = \phi_{A} + \pi$, and $\theta_{B'} = \pi - \theta_{A'}$, $\phi_{B'} = \phi_{A'} + \pi$, we utilise the identities $\Lambda_B = \Lambda_A$, $\Lambda_{B'} = \Lambda_{A'}$, $F(\boldsymbol{q}_A, \boldsymbol{q}_B) = \frac{1}{4}\Lambda_A$, and $F(\boldsymbol{q}_{A'}, \boldsymbol{q}_{B'}) = \frac{1}{4}\Lambda_{A'}$.
This yields the simplified generalised phases
\begin{align}
\Phi_{-} &= \cos\left[ \frac{\pi d}{\lambda}(\cos\theta_{A} - \cos\theta_{A'}) \right], \\
\Phi_{+} &= \cos\left[ \frac{\pi d}{\lambda}(\cos\theta_{A} + \cos\theta_{A'}) \right].
\end{align}

\begin{table*}[htbp]
    \centering
    \caption{Upper-triangular polarisation-traced two-photon density matrix elements at zero delay ($G^{(2)}(0)$ correlations); lower-triangular elements follow by Hermiticity ($\rho_{j,i} = \rho_{i,j}^*$).}
    \label{tab:density_matrix}
    \renewcommand{\arraystretch}{1.5}
    \begin{tabular}{cccc}
    \hline\hline
    Index & $G^{(2)}(0)$ Operator & General Correlations $G^{(2)}$ & Antipodal Correlations \\
    \hline
    $\rho_{0,0}$ & $\sum_{p_1,p_2}\mathrm{Tr}\!\left[\sigma_{\boldsymbol{q}_{A'},p_2}^+ \sigma_{\boldsymbol{q}_{A'},p_2}^- \sigma_{\boldsymbol{q}_A,p_1}^- \rho \sigma_{\boldsymbol{q}_A,p_1}^+\right]$ & $\frac{1}{4} n_{ee}\Lambda_{A}\Lambda_{A'} \Phi^2(\boldsymbol{q}_A, \boldsymbol{q}_{A'})$ & $\frac{1}{4} n_{ee}\Lambda_{A}\Lambda_{A'} \Phi_{-}^2$ \\
    $\rho_{0,1}$ & $\sum_{p_1,p_2}\mathrm{Tr}\!\left[\sigma_{\boldsymbol{q}_{B'},p_2}^+ \sigma_{\boldsymbol{q}_{A'},p_2}^- \sigma_{\boldsymbol{q}_A,p_1}^- \rho \sigma_{\boldsymbol{q}_A,p_1}^+\right]$ & $n_{ee}\Lambda_{A} F(\boldsymbol{q}_{A'}, \boldsymbol{q}_{B'}) \Phi(\boldsymbol{q}_A, \boldsymbol{q}_{A'}) \Phi(\boldsymbol{q}_A, \boldsymbol{q}_{B'})$ & $\frac{1}{4} n_{ee}\Lambda_{A}\Lambda_{A'} \Phi_{-} \Phi_{+}$ \\
    $\rho_{0,2}$ & $\sum_{p_1,p_2}\mathrm{Tr}\!\left[\sigma_{\boldsymbol{q}_{A'},p_2}^+ \sigma_{\boldsymbol{q}_{A'},p_2}^- \sigma_{\boldsymbol{q}_A,p_1}^- \rho \sigma_{\boldsymbol{q}_B,p_1}^+\right]$ & $n_{ee}\Lambda_{A'} F(\boldsymbol{q}_{A}, \boldsymbol{q}_{B}) \Phi(\boldsymbol{q}_A, \boldsymbol{q}_{A'}) \Phi(\boldsymbol{q}_B, \boldsymbol{q}_{A'})$ & $\frac{1}{4} n_{ee}\Lambda_{A}\Lambda_{A'} \Phi_{-} \Phi_{+}$ \\
    $\rho_{0,3}$ & $\sum_{p_1,p_2}\mathrm{Tr}\!\left[\sigma_{\boldsymbol{q}_{B'},p_2}^+ \sigma_{\boldsymbol{q}_{A'},p_2}^- \sigma_{\boldsymbol{q}_A,p_1}^- \rho \sigma_{\boldsymbol{q}_B,p_1}^+\right]$ & $4 n_{ee} F(\boldsymbol{q}_{A}, \boldsymbol{q}_{B}) F(\boldsymbol{q}_{A'}, \boldsymbol{q}_{B'}) \Phi(\boldsymbol{q}_A, \boldsymbol{q}_{A'}) \Phi(\boldsymbol{q}_B, \boldsymbol{q}_{B'})$ & $\frac{1}{4} n_{ee}\Lambda_{A}\Lambda_{A'} \Phi_{-}^2$ \\
    $\rho_{1,1}$ & $\sum_{p_1,p_2}\mathrm{Tr}\!\left[\sigma_{\boldsymbol{q}_{B'},p_2}^+ \sigma_{\boldsymbol{q}_{B'},p_2}^- \sigma_{\boldsymbol{q}_A,p_1}^- \rho \sigma_{\boldsymbol{q}_A,p_1}^+\right]$ & $\frac{1}{4} n_{ee}\Lambda_{A}\Lambda_{B'} \Phi^2(\boldsymbol{q}_A, \boldsymbol{q}_{B'})$ & $\frac{1}{4} n_{ee}\Lambda_{A}\Lambda_{A'} \Phi_{+}^2$ \\
    $\rho_{1,2}$ & $\sum_{p_1,p_2}\mathrm{Tr}\!\left[\sigma_{\boldsymbol{q}_{A'},p_2}^+ \sigma_{\boldsymbol{q}_{B'},p_2}^- \sigma_{\boldsymbol{q}_A,p_1}^- \rho \sigma_{\boldsymbol{q}_B,p_1}^+\right]$ & $4 n_{ee} F(\boldsymbol{q}_{A}, \boldsymbol{q}_{B}) F(\boldsymbol{q}_{A'}, \boldsymbol{q}_{B'}) \Phi(\boldsymbol{q}_A, \boldsymbol{q}_{B'}) \Phi(\boldsymbol{q}_B, \boldsymbol{q}_{A'})$ & $\frac{1}{4} n_{ee}\Lambda_{A}\Lambda_{A'} \Phi_{+}^2$ \\
    $\rho_{1,3}$ & $\sum_{p_1,p_2}\mathrm{Tr}\!\left[\sigma_{\boldsymbol{q}_{B'},p_2}^+ \sigma_{\boldsymbol{q}_{B'},p_2}^- \sigma_{\boldsymbol{q}_A,p_1}^- \rho \sigma_{\boldsymbol{q}_B,p_1}^+\right]$ & $n_{ee}\Lambda_{B'} F(\boldsymbol{q}_{A}, \boldsymbol{q}_{B}) \Phi(\boldsymbol{q}_A, \boldsymbol{q}_{B'}) \Phi(\boldsymbol{q}_B, \boldsymbol{q}_{B'})$ & $\frac{1}{4} n_{ee}\Lambda_{A}\Lambda_{A'} \Phi_{+} \Phi_{-}$ \\
    $\rho_{2,2}$ & $\sum_{p_1,p_2}\mathrm{Tr}\!\left[\sigma_{\boldsymbol{q}_{A'},p_2}^+ \sigma_{\boldsymbol{q}_{A'},p_2}^- \sigma_{\boldsymbol{q}_B,p_1}^- \rho \sigma_{\boldsymbol{q}_B,p_1}^+\right]$ & $\frac{1}{4} n_{ee}\Lambda_{B}\Lambda_{A'} \Phi^2(\boldsymbol{q}_B, \boldsymbol{q}_{A'})$ & $\frac{1}{4} n_{ee}\Lambda_{A}\Lambda_{A'} \Phi_{+}^2$ \\
    $\rho_{2,3}$ & $\sum_{p_1,p_2}\mathrm{Tr}\!\left[\sigma_{\boldsymbol{q}_{B'},p_2}^+ \sigma_{\boldsymbol{q}_{A'},p_2}^- \sigma_{\boldsymbol{q}_B,p_1}^- \rho \sigma_{\boldsymbol{q}_B,p_1}^+\right]$ & $n_{ee}\Lambda_{B} F(\boldsymbol{q}_{A'}, \boldsymbol{q}_{B'}) \Phi(\boldsymbol{q}_B, \boldsymbol{q}_{A'}) \Phi(\boldsymbol{q}_B, \boldsymbol{q}_{B'})$ & $\frac{1}{4} n_{ee}\Lambda_{A}\Lambda_{A'} \Phi_{+} \Phi_{-}$ \\
    $\rho_{3,3}$ & $\sum_{p_1,p_2}\mathrm{Tr}\!\left[\sigma_{\boldsymbol{q}_{B'},p_2}^+ \sigma_{\boldsymbol{q}_{B'},p_2}^- \sigma_{\boldsymbol{q}_B,p_1}^- \rho \sigma_{\boldsymbol{q}_B,p_1}^+\right]$ & $\frac{1}{4} n_{ee}\Lambda_{B}\Lambda_{B'} \Phi^2(\boldsymbol{q}_B, \boldsymbol{q}_{B'})$ & $\frac{1}{4} n_{ee}\Lambda_{A}\Lambda_{A'} \Phi_{-}^2$ \\
    \hline\hline
    \end{tabular}
\end{table*}

Furthermore, if we consider the subsequent pairs of photons collected along the exact same spatial mode ($\theta_{A} = \theta_{A'} \equiv \theta$), the interference phases simplify to $\Phi_- = 1$ and $\Phi_+ = \cos\left(\frac{2\pi d}{\lambda}\cos\theta\right) \equiv \Phi$. 
Substituting these conditions back into the density matrix, the $4\times 4$ matrix factors into an outer product 
\begin{equation}
\rho = \frac{1}{2(1+\Phi^2)} \begin{pmatrix} 1 \\ \Phi \\ \Phi \\ 1 \end{pmatrix} \begin{pmatrix} 1 & \Phi & \Phi & 1 \end{pmatrix}.
\end{equation}
Because this represents a pure state, we can determine the degree of entanglement by evaluating the pure-state concurrence $\mathcal{C} = 2|ad - bc|$ \cite{PhysRevLett.80.2245}, which is given by
\begin{equation}\label{eq:concurrence}
\mathcal{C} = 2 \frac{1}{2(1+\Phi^2)} |1 \cdot 1 - \Phi \cdot \Phi| = \frac{1 - \Phi^2}{1 + \Phi^2}.
\end{equation}
The entanglement of the post-selected antipodal pairs is thus given entirely by the phase difference $\Phi$. This direct relationship allows us to determine the optimal tilt angle for any given distance between the emitters [see Sec.~\ref{sec:tilted_nonantipodal}]. 

In the simultaneous detection limit ($\tau \to 0$), the distinction between early and late photon arrival times vanishes, and the path-entangled state reduces to a two-photon NOON state $|\Psi_{\boldsymbol{q}_A, \boldsymbol{q}_B}^{\text{NOON}}\rangle = \frac{1}{\sqrt{2}}(|2_{\boldsymbol{q}_A}, 0\rangle + |0, 2_{\boldsymbol{q}_B}\rangle)$ for spatially distinct detection modes $\boldsymbol{q}_A$ and $\boldsymbol{q}_B$.
The fidelity $\mathcal{F}$ of the reconstructed unnormalised two-photon density matrix $\rho$ with respect to this ideal target state is obtained by projecting $|\Psi_{\boldsymbol{q}_A, \boldsymbol{q}_B}^{\text{NOON}}\rangle$ onto $\rho$, which yields
\begin{align}
\mathcal{F} &= \frac{1}{\text{Tr}(\rho)} \langle \Psi^{\text{NOON}}_{\boldsymbol{q}_A, \boldsymbol{q}_B} | \rho | \Psi^{\text{NOON}}_{\boldsymbol{q}_A, \boldsymbol{q}_B} \rangle \nonumber \\
&= \frac{1}{2\text{Tr}(\rho)} \left( \langle \boldsymbol{q}_A, \boldsymbol{q}_A | + \langle \boldsymbol{q}_B, \boldsymbol{q}_B | \right) \rho \left( |\boldsymbol{q}_A, \boldsymbol{q}_A\rangle + |\boldsymbol{q}_B, \boldsymbol{q}_B\rangle \right) \nonumber \\
&= \frac{1}{2\text{Tr}(\rho)} \left( \rho_{00} + \rho_{33} + \rho_{03} + \rho_{30} \right). \label{eq:gen_fidelity}
\end{align}
In the limit of point-like antipodal detection, the system reduces to a pure state. Substituting the corresponding density matrix elements derived in Table \ref{tab:density_matrix}, the double-click probabilities and coherence terms evaluate to unity ($\rho_{00} = \rho_{33} = \rho_{03} = \rho_{30} = 1$), while the cross-coincidence probabilities are defined by the inter-emitter phase, $\rho_{11} = \rho_{22} = \Phi^2$. 
Applying these idealised parameters to Eq.~\eqref{eq:gen_fidelity}, the fidelity simplifies to $\mathcal{F}  = \frac{1}{1 + \Phi^2}$.
This confirms that the NOON state fidelity for point detectors is bounded by the inter-emitter phase, converging to $\mathcal{F} = 1$ when cross-coincidences are fully suppressed ($\Phi = 0$).
Equation~\eqref{eq:gen_fidelity} also provides the exact form evaluated for finite detector apertures, where independently averaging the general correlation elements of Table~\ref{tab:density_matrix} over $\boldsymbol{q}_A, \boldsymbol{q}_{A'} \in \Omega_A$ and $\boldsymbol{q}_B, \boldsymbol{q}_{B'} \in \Omega_B$ reduces the off-diagonal coherence ($\rho_{03}, \rho_{30}$) and populates the distinguishable cross-coincidence elements ($\rho_{11}, \rho_{22}$), thus pushing the fidelity to $0.25$.


\section{Delayed Entanglement Recovery under Antipodal Detection}
\label{app:transcendental}
\begin{figure}[h!]
    \centering
    \includegraphics[width=0.8\textwidth]{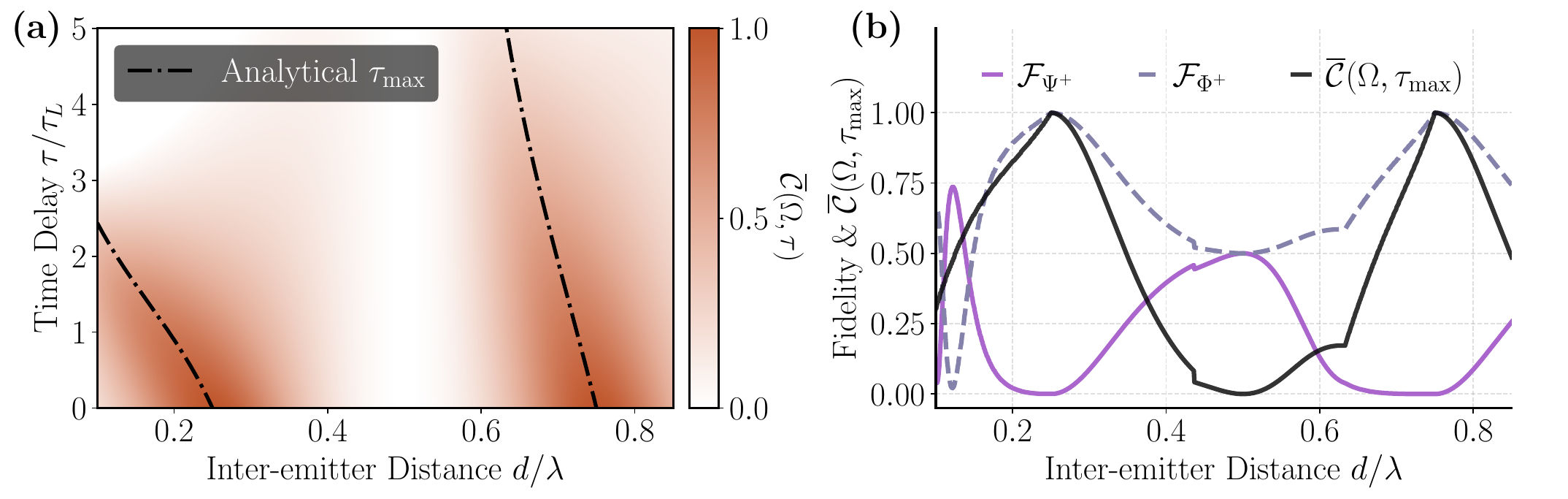}
    \caption{\justifying (a) Temporal dynamics of the two-photon concurrence $\mathcal{C}$ as a function of the inter-emitter distance $d/\lambda$ and delay time $\tau/\tau_L$. The overlaid dot-dashed curve evaluates the analytical $\tau_{\mathrm{max}}$. (b) Reconstructed two-photon concurrence $\mathcal{C}$ and Bell state fidelities ($\mathcal{F}_{\Psi^+}$ and $\mathcal{F}_{\Phi^+}$) evaluated strictly at the time of high concurrence $\tau_{\mathrm{max}}$.}
    \label{fig:combined_concurrence}
\end{figure}

The system is projected onto the $|\psi_{\boldsymbol{q}_A}\rangle = \frac{1}{\sqrt{2}}\left(e^{i\boldsymbol{q}_A \cdot \boldsymbol{d}/2} |e_{1} g_{2}\rangle + e^{-i\boldsymbol{q}_A \cdot \boldsymbol{d}/2} |g_{1} e_{2}\rangle\right)$ state upon detecting the first photon along wavevector $\boldsymbol{q}_A$. 
This site-basis representation of the state can be written in the diagonal basis of symmetric and anti-symmetric states by substituting $|e_1g_2\rangle = \frac{1}{\sqrt{2}}(|+\rangle + |-\rangle)$ and $|g_1e_2\rangle = \frac{1}{\sqrt{2}}(|+\rangle - |-\rangle)$, which gives
\begin{equation}\label{eq:psiq_composition}
    |\psi_{\boldsymbol{q}_A}\rangle = \cos\left(\frac{\boldsymbol{q}_A \cdot \boldsymbol{r}}{2}\right) |+\rangle + i \sin\left(\frac{\boldsymbol{q}_A \cdot \boldsymbol{r}}{2}\right) |-\rangle.
\end{equation}
The initial density matrix is thus, $\rho(0) = |\psi_{\boldsymbol{q}_A}\rangle\langle\psi_{\boldsymbol{q}_A}|$ with matrix elements $\rho_{++}(0) = \cos^2(\boldsymbol{q}_A \cdot \boldsymbol{d}/2)$, $\rho_{--}(0) = \sin^2(\boldsymbol{q}_A \cdot \boldsymbol{d}/2)$, and $\rho_{+-}(0) = -\frac{i}{2}\sin(\boldsymbol{q}_A \cdot \boldsymbol{d})$.
The system evolves under the effect of collective decay rates $\Gamma_\pm = \Gamma_0 \pm \Gamma_{12}$ and the dipole--dipole energy splitting $J$. 
Under zero dephasing, we can write down the exact analytical Liouville equations and derive the time-delayed density matrix $\rho(\tau)$ elements, which take the form 
\begin{equation}
    \begin{aligned}
        \rho_{++}(\tau) &= \cos^2\left(\frac{\boldsymbol{q}_A \cdot \boldsymbol{r}}{2}\right) e^{-(\Gamma_0 + \Gamma_{12})\tau},\\
        \rho_{--}(\tau) &= \sin^2\left(\frac{\boldsymbol{q}_A \cdot \boldsymbol{r}}{2}\right) e^{-(\Gamma_0 - \Gamma_{12})\tau},\\
        \rho_{+-}(\tau) &= \frac{i}{2}\sin(\boldsymbol{q}_A \cdot \boldsymbol{r}) e^{-\Gamma_0 \tau} e^{-iJ\tau},\\
        \rho_{-+}(\tau) &= -\frac{i}{2}\sin(\boldsymbol{q}_A \cdot \boldsymbol{r}) e^{-\Gamma_0 \tau} e^{iJ\tau}.
    \end{aligned}
\end{equation}
To find the probability of detecting the second photon along wavevector $\boldsymbol{q}_B$, we define the second single-excitation state $|\psi_{\boldsymbol{q}_B}\rangle = \cos\left(\frac{\boldsymbol{q}_B \cdot \boldsymbol{r}}{2}\right) |+\rangle + i \sin\left(\frac{\boldsymbol{q}_B \cdot \boldsymbol{r}}{2}\right) |-\rangle$. 
Thus, the generalised cross-coincidence probability is the expectation value $\Phi(\tau) = \langle \psi_{\boldsymbol{q}_B} | \rho(\tau) | \psi_{\boldsymbol{q}_B} \rangle$, where the coherent evolution during $\tau$ imparts a relative dynamic phase to the system.
Expanding and then substituting the values of $\rho(\tau)$ we get
\begin{equation}
\begin{aligned}
    \Phi(\tau) &= \cos^2\left(\frac{\boldsymbol{q}_B \cdot \boldsymbol{r}}{2}\right) \rho_{++}(\tau) + \sin^2\left(\frac{\boldsymbol{q}_B \cdot \boldsymbol{r}}{2}\right) \rho_{--}(\tau) + \left[ \frac{i}{2}\sin(\boldsymbol{q}_B \cdot \boldsymbol{r}) \rho_{+-}(\tau) + c.c. \right]\\
    &= e^{-\Gamma_0 \tau} \Big[ \cos^2\left(\frac{\boldsymbol{q}_A \cdot \boldsymbol{r}}{2}\right) \cos^2\left(\frac{\boldsymbol{q}_B \cdot \boldsymbol{r}}{2}\right) e^{-\Gamma_{12}\tau} + \sin^2\left(\frac{\boldsymbol{q}_A \cdot \boldsymbol{r}}{2}\right) \sin^2\left(\frac{\boldsymbol{q}_B \cdot \boldsymbol{r}}{2}\right) e^{\Gamma_{12}\tau}  + \frac{1}{2} \sin(\boldsymbol{q}_A \cdot \boldsymbol{r}) \sin(\boldsymbol{q}_B \cdot \boldsymbol{r}) \cos(J\tau) \Big].
\end{aligned}
\end{equation}
For antipodal detection, i.e.~$\boldsymbol{q}_B = -\boldsymbol{q}_A$, and negligible dipole interaction this simplifies further to
\begin{equation}
\begin{aligned}\label{eq:tau_trans_wc}
    \Phi(\tau) & = e^{-\Gamma_0 \tau}  \left[ \cos^2\left(\frac{\boldsymbol{q}_A \cdot \boldsymbol{r}}{2}\right) e^{-\Gamma_{12}\tau/2} - \sin^2\left(\frac{\boldsymbol{q}_A \cdot \boldsymbol{r}}{2}\right) e^{\Gamma_{12}\tau/2} \right]^2.
\end{aligned}
\end{equation}
Thus, at time-delays at which $\Phi(\tau_{\mathrm{max}})=0$, we get zero cross-coincidence and hence a path-entangled Bell state is given by $\tau_{\mathrm{max}} = \frac{1}{\Gamma_{12}} \ln\left( \cot^2\left(\frac{\boldsymbol{q}_A \cdot \boldsymbol{r}}{2}\right) \right)$.
This analytically calculated time-delay tells us exactly when the cross-coincidence is minimal and the concurrence of the two-photon state is maximum. To demonstrate this, we plot the distance dependence of concurrence as a heat map with respect to the time delay in Fig.~\ref{fig:combined_concurrence}(a). 
We observe that under finite dephasing of $\gamma_{d} = 0.1 \Gamma_{0}$, the delayed occurrence of entanglement at inter-emitter distances $d \neq (2n+1)\lambda/4$ predicted by the analytical $\tau_{\mathrm{max}}$ vanishes.

Once we know the time at which we observe a high concurrence, we can certify the entangled state generated. 
To this end, we calculate the fidelity of the generated state with respect to the $|\Phi^{+}\rangle$ and $|\Psi^{+}\rangle$ Bell state.
We use the $\tau_{\mathrm{max}}$  to find the maximum concurrence (and the corresponding state) at any given distance between $0.1 \lambda$ and $0.85 \lambda$.
We start at $0.1\lambda$ distance, such that, the dipole coupling is sufficiently small and $\tau_{\text{max}}$ is valid. 
In Fig.\ref{fig:combined_concurrence}(b), we observe that while the larger inter-emitter separations successfully creates the optimal $|\Phi^+\rangle$ state at specific nodes $d = (2n+1)\lambda/4$, smaller separations show rapid coherent mixing between the symmetric and antisymmetric Bell states due to a non-negligible dipole-dipole interaction, making the superradiant regime further unsuitable for two-photon Bell state generation.

Next, we define the operators and symbols used to denote different scenarios of spatial and temporal integration evaluated in this work. 
When we consider realistic detectors with finite numerical apertures, we average over the collection solid angle $\Omega$. 
This integration over multiple emission wavevectors induces a spatial phase averaging. 
Alongside this we also consider time-correlated measurements, where we integrate over the temporal decay profile of the primary emission event $t_{1}$ and accumulate counts over a finite coincidence window $w$. The resulting notations distinguishing the instantaneous, zero-delay, and gate-integrated variables is shown in Table~\ref{tab:integration_hierarchy}.

\begin{table}[h!]
\centering
\caption{Two-photon coincidences, density matrices, and concurrence, categorised according to the degree of freedom of integration (spatial / temporal or both).}
\label{tab:integration_hierarchy}
\renewcommand{\arraystretch}{1.5}
\begin{tabular}{p{3.5cm} p{11.0cm} c c}
\hline\hline
Integration Regime & Photon Coincidence Function & Density Matrix & Concurrence \\
\hline
Zero Time-Delay \newline ($\tau \to 0$) & $\overline{G}_{\mu,\nu,\mu',\nu'}^{(2)}(\Omega,0) = \lim_{\tau \to 0} \int_{\Omega} d\Omega \int_{0}^{\infty} dt_{1} \langle \sigma_{q_{\mu'}}^{+}(t_{1}) \sigma_{q_{\nu'}}^{+}(t_{1}+\tau) \sigma_{q_{\nu}}^{-}(t_{1}+\tau) \sigma_{q_{\mu}}^{-}(t_{1}) \rangle$ & $\rho(\Omega)$ & $\mathcal{C}(\Omega)$ \\
Instantaneous Delay \newline ($\tau > 0$) & $\overline{G}_{\mu,\nu,\mu',\nu'}^{(2)}(\Omega,\tau)$ & $\overline{\rho}(\Omega, \tau)$ & $\overline{\mathcal{C}}(\Omega, \tau)$ \\
Finite Temporal Gate \newline ($w$) & $\overline{\overline{G}}_{\mu,\nu,\mu',\nu'}^{(2)}(\Omega,w) = \int_{\Omega} d\Omega \int_{\tau_{g}(\Omega)}^{\tau_{g}(\Omega)+w} d\tau \overline{G}_{\mu,\nu,\mu',\nu'}^{(2)}(\tau)$ & $\overline{\overline{\rho}}(\Omega, w)$ & $\overline{\overline{\mathcal{C}}}(\Omega, w)$ \\
\hline\hline
\end{tabular}
\end{table}


\section{Off-axis detection}
\label{sec:tilted_nonantipodal} 
\begin{figure}[h!]
    \centering
    \includegraphics[width=0.9\textwidth]{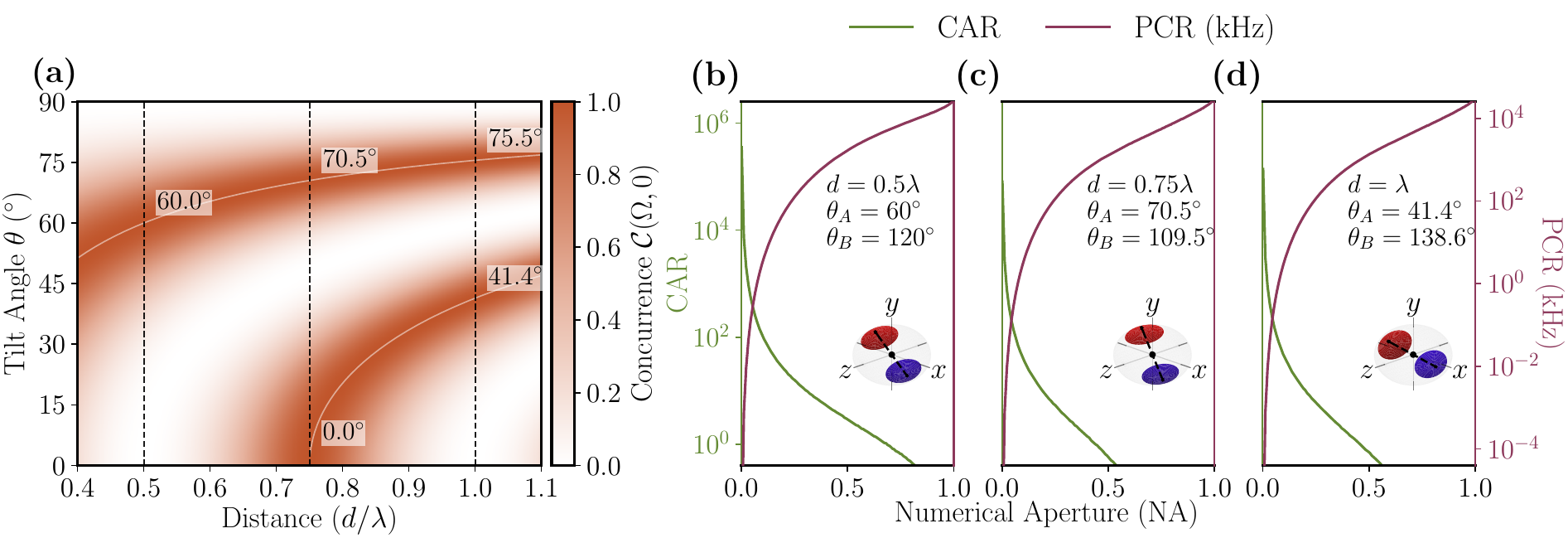}
    \caption{\justifying Path entanglement and finite-aperture effects for intermediate inter-emitter separations. (a) Heatmap of two-photon concurrence $\mathcal{C}$ evaluated in the simultaneous detection limit as a function of inter-emitter distance $d/\lambda$ and detector tilt angle $\theta$. Dashed vertical lines indicate the specific parameter slices we analyse. (b--d) Coincidence-to-accidental ratio (CAR) and photon coincidence rate (PCR) as a function of the numerical aperture (NA). Both quantities are plotted on a logarithmic scale. Detectors are positioned in an antipodal configuration ($\phi_B = \phi_A + 180^{\circ}$). Insets visualise the corresponding 3D spherical collection geometries, illustrating the detector collection apertures for an NA of $0.5$ (red and blue regions).}
    \label{fig:zero-delay-tilted-antipodal}
\end{figure}

The on-axis phase condition required for deterministic entanglement generation fails for intermediate distances $d \neq (2n+1)\lambda/4$. However, this limitation can be circumvented by using the geometry of free-space emission. By plotting the analytical two-photon concurrence under antipodal detection (see Table~\ref{tab:density_matrix}) as a heatmap in Fig.~\ref{fig:zero-delay-tilted-antipodal}(a), we map the accessible parameter space for varying detector tilt angles $\theta$ with respect to the inter-emitter axis.
The bright bands in the heatmap indicate that highly entangled photons ($\mathcal{C}=1$) can still be harvested at any arbitrary separation by tilting the collection axis to specific optimal polar angles $\theta$. The specific azimuthal orientation ($\phi$) does not alter this idealised point-detector concurrence. To maximise the collected intensity however, the detectors should be oriented orthogonally to the dipole direction. Furthermore, maintaining the two detectors in opposite azimuthal planes ($\phi_B = \phi_A + 180^{\circ}$) ensures the collection apertures remain distinct. This is essential in order to cleanly define the bipartite Hilbert space and allows for the maximum possible solid-angle averaging before the collection regions begin to overlap.

In Fig.~\ref{fig:zero-delay-tilted-antipodal}(b--d), we analyse the robustness of this tilted detection scheme against finite-aperture effects for three distinct intermediate distances ($d = \frac{\lambda}{2}$, $\frac{3\lambda}{4}$, and $\lambda$). 
Here, the Coincidence-to-Accidental Ratio (CAR) is defined as $(R_{AB} - R_{\text{acc}})/R_{\text{acc}}$, where $R_{AB}$ is the sum of the coincident detections $G_{A,A}^{(2)}$ or $G_{B,B}^{(2)}$ and $R_{\text{acc}}$ is the accidental coincidence rate $G_{A,B}^{(2)}$ or $G_{B,A}^{(2)}$. 
On the other hand, the Photon Coincidence Rate is the total detected photon flux $\text{PCR} = (R_{AB} + R_{\text{acc}}) \times R_{\text{rep}} \times \eta$ in units of kHz. We assume an excitation repetition rate $R_{\text{rep}} = \Gamma_0 / 5$, corresponding to an excitation period of five lifetimes ($5\tau_L$) to ensure the two-level emitters fully de-excite between consecutive pulses, and consider the overall detection efficiency $\eta$ to be $50\%$ to account for detector dead times and other losses. Similar to the optimal on-axis separations discussed in the main paper, the CAR is highest for point-like detection and falls as the aperture widens. Because the off-axis interference fringes are structurally narrower, the regions of high CAR are more localised, causing the entanglement to fall off faster with increasing aperture compared to the $d = \frac{\lambda}{4}$ separation case. Meanwhile, the PCR shows the expected trade-off, rising smoothly to higher values as the collection domains expand.
Similar to the optimal on-axis separations discussed in the main paper, the Coincidence-to-Accidental Ratio (CAR) is highest for point-like detection and falls as the aperture widens. 
Because the off-axis interference fringes are structurally narrower, the regions of high CAR are more localised, causing the entanglement to fall off faster with increasing aperture compared to the $d=\frac{\lambda}{4}$ separation case. 
Meanwhile, the Photon Coincidence Rate (PCR) show the expected trade-off, rising smoothly to higher values as the collection domains expand.
 
The tilted configuration shows that one can generate highly entangled photon pairs at intermediate distances by satisfying the phase condition off-axis, so that strict antipodal placement of detectors is not necessary when multiple interference paths exist.
Furthermore, in many practical solid-state implementations, light can only be efficiently collected from the top-facing surface of the sample. 
In this section, we provide an analysis of highly efficient entanglement harvesting by collecting photons entirely from the upper hemisphere. 
\begin{figure}[h!]
    \centering
    \includegraphics[width=0.8\textwidth]{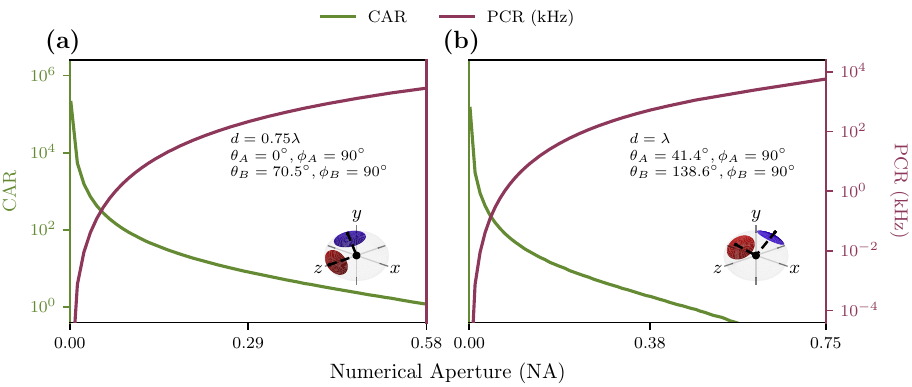}
    \caption{\justifying Coincidence-to-accidental ratio (CAR) and photon coincidence rate (PCR) as a function of the numerical aperture (NA). Both quantities are plotted on a logarithmic scale. The detectors are maintained in non-antipodal configurations at distances of (a) $d=\frac{3\lambda}{4}$ and (b) $d=\lambda$. Insets visualise the corresponding 3D collection geometries, with arrows from the origin indicating the collection axes for the two detectors (red and blue regions).}
    \label{fig:zero-delay-non-antipodal}
\end{figure}
In Fig.~\ref{fig:zero-delay-non-antipodal}(a) we analyse the case where inter-emitter separation is $d = \frac{3\lambda}{4}$. As shown in Fig.~\ref{fig:zero-delay-tilted-antipodal}(a), there exist two antipodal detector geometries which collect highly entangled photons, on-axis (tilt angle $\theta = 0.0^{\circ}$) and off-axis (tilt angle $\theta = 70.5^{\circ}$). 
The latter suffers from  more localised radiation lobes, leading to a rapid decrease in concurrence with increasing detection solid angle.
However, in Fig.~\ref{fig:zero-delay-non-antipodal}(a) we show that, these two distinct paths themselves satisfy the phase condition $(\boldsymbol{q}_A - \boldsymbol{q}_B)\cdot\boldsymbol{d} = \pi$. 
This enables us to collect from the top hemisphere only and get highly entangled photons as shown by the CAR and PCR. 
Crucially, to maintain a valid bipartite Hilbert space, the collapse operators associated with the two spatial modes must remain strictly orthogonal, satisfying the commutation relation $[a_{A}, a_{B}^{\dagger}] = 0$. 
This means that each detector aperture can't span a hemisphere without the solid-angles overlapping with one another.
Hence, the PCR is especially low, more so at smaller apertures where the concurrence is high.
We also explore the case of $d = \lambda$, where we can simply change the azimuthal angle to collect the part of the doughnut shaped lobe which lies along the $y$ direction. 
This configuration is especially beneficial if the experiment is only able to access the interference patterns in the top half of the sample at the cost of low counts.


\section{Path-entanglement in condensed-matter platforms and SPDC}\label{sec:polaron_formation}
In typical condensed-matter systems, the emitters couple strongly to their local vibrational environments.
This coupling results in the dissipation of a fraction of their transition energy into the vibrational modes, reducing the probability of emitting a coherent photon into the zero-phonon line (ZPL). 
This probability scales with the Debye-Waller factor $\mathcal{F}_{DW}$ with the emission events forming a broad phonon sideband.
Emitting photons into the phonon sideband leaves residual which-path information in the local vibrational environment, resulting in the emission of distinguishable photons, which suppresses the path-entanglement \cite{iles2017phonon}.

The suppression is quantified by transforming the system into the polaron frame using the unitary operator $U_{P}=e^{S}$.
For a two-emitter system coupled to independent local vibrational baths, $S=\sum_{m,k}\sigma_m^+\sigma_m^- (g_{m,k}/\omega_{m,k})(b_{m,k}^{\dagger}-b_{m,k})$.
Here, $g_{k}$ is the system-bath coupling strength, and $b_{m,k}^{(\dagger)}$ are the annihilation (creation) operators for the $k$-th phonon mode of frequency $\omega_{m,k}$ associated with the $m$-th emitter. 
This transformation diagonalises the strong exciton-phonon interaction, yielding renormalised system parameters. 
The optical transition operators transform as $\tilde{\sigma}_{m}^{\pm} = U_{P} \sigma_{m}^{\pm} U_{P}^{\dagger} = \mathcal{B}_{m}^{\pm}\sigma_{m}^{\pm}$, with the bath displacement operators given by $\mathcal{B}_{m}^{\pm} = \exp\big[\pm \sum_{k} \frac{g_{m,k}}{\omega_{m,k}} (b_{m,k}^{\dagger}-b_{m,k})\big]$. 
The calculation of the two-photon density matrix $\overline{\rho}(\tau)$ involves two separate channels which are subject to the polaron dressing: the temporal propagation of the system state via the Bloch-Redfield dissipator (with renormalised system parameters and rates) and the emission of photons into the phonon sideband which affects the coincidence measurements $\overline{G}^{(2)}_{\mu,\nu,\mu',\nu'}(\tau)$. 

During the temporal propagation, the coherent dipole interaction $J$ and dissipative coupling $\Gamma_{12}$ are dressed by a weighting factor $P_{vib}$ \cite{10.1021/acs.jpclett.9b01349, 10.1063/5.0281761}. For cross-site interactions, $P_{vib}$ equates to the Debye-Waller factor $\mathcal{F}_{DW}$, where $\mathcal{F}_{DW} = \exp\{-\int_{0}^{\infty} d\omega \frac{\mathcal{J}(\omega)}{\omega^{2}} \coth(\frac{\hbar\omega}{2k_{B}T})\}$. 
Here, $\mathcal{J}(\omega)$ is assumed to be a super-Ohmic spectral density with an exponential cut-off, $\mathcal{J}(\omega) = \frac{\lambda_{0}}{2\omega_{c}^{3}} \omega^{3} e^{-\omega/\omega_{c}}$, parameterised by the reorganisation energy $\lambda_{0}$ and the cut-off frequency $\omega_{c}$. 
At intermediate sub-wavelength separations we explore in this paper (e.g., $d = \frac{\lambda}{4}$), the bare couplings $J$ and $\Gamma_{12}$ remain finite, and their polaron-induced renormalisation affects the decay dynamics \cite{10.1021/acs.jpclett.9b01349, 10.1063/5.0281761}.

However, this dressing plays a secondary role relative to the instantaneous polaron suppression in the optical signatures at the zero-delay limit ($\tau_{\text{ph}} \ll \tau \ll \tau_L$, where $\tau_{\text{ph}} \sim \omega_c^{-1}$ is the phonon bath relaxation time) \cite{PhysRevResearch.5.013176}.
The primary suppression of concurrence originates from the polaron dressing of the individual transition operators $\tilde{\sigma}_m^{\pm} = \mathcal{B}_m^{\pm}\sigma_m^{\pm}$ within the four-point photon coincidence $\overline{G}^{(2)}_{\mu,\nu,\mu',\nu'}(\tau)$, corresponding to the emission of distinguishable photons into the phonon sideband.
Expanding $\overline{G}^{(2)}_{\mu,\nu,\mu',\nu'}(\tau)$ into site-resolved emission operators with early ($t_1$) site indices $k, l \in \{1, 2\}$ and late ($t_1+\tau$) site indices $i, j \in \{1, 2\}$, the fast relaxation of the phonon bath ($\tau_{\text{ph}} \ll \tau_L$), pathways where the ket and bra operators act on the same site ($k = l$ and $i = j$) yield $\langle \mathcal{B}_k^+(t_1)\mathcal{B}_k^-(t_1)\rangle \langle \mathcal{B}_i^+(t_1+\tau)\mathcal{B}_i^-(t_1+\tau)\rangle = 1$ since $\mathcal{B}_m^+\mathcal{B}_m^- = \mathbb{I}$, remaining unaffected by the vibrational environment.
Conversely, two-photon interference pathways require inter-emitter coherences at both the early ($k \neq l$) and late ($i \neq j$) emission times.
Tracing over the independent local baths factorises the bath correlation function into the product of single-operator expectation values ($\langle \mathcal{B}_m^{\pm} \rangle = \sqrt{\mathcal{F}_{DW}}$),
\begin{equation}
\langle \mathcal{B}_{l}^{+}(t_1)\mathcal{B}_{k}^{-}(t_1)\rangle \langle \mathcal{B}_{i}^{+}(t_1+\tau)\mathcal{B}_{j}^{-}(t_1+\tau)\rangle = \langle \mathcal{B}_{l}^{+} \rangle \langle \mathcal{B}_{k}^{-} \rangle \langle \mathcal{B}_{i}^{+} \rangle \langle \mathcal{B}_{j}^{-} \rangle = \mathcal{F}_{DW}^{2} \quad (k \neq l,\, i \neq j).
\end{equation}
Consequently, the cross-site two-photon interference terms are suppressed by $\mathcal{F}_{DW}^2$, preventing the complete destructive interference of cross-coincidences ($\rho_{11}, \rho_{22} \propto 1 - \mathcal{F}_{DW}^2$) relative to the Bell-state terms ($\rho_{00}, \rho_{33}, \rho_{03}, \rho_{30} \propto 1 + \mathcal{F}_{DW}^2$) and reducing the zero-delay concurrence to $\overline{\mathcal{C}}(0) = \mathcal{F}_{DW}^{2}$. 
We calculate the operational range of an entangled photon source using free-space emission from various single-photon emitters like quantum dots, molecular emitters, defect centers, and two-dimensional materials.
We summarise the material parameters which determine the distillable entanglement bounds and the indistinguishability discussed in the main text in the Table~\ref{tab:sps_platforms}.

\begin{table}[h!]
    \centering
    \renewcommand{\arraystretch}{1.3}
    \resizebox{\textwidth}{!}{
    \begin{tabular}{l c c c c c c}
        \hline\hline
        \textbf{Platform} & \textbf{Energy (eV)} & $T$ \textbf{(K)} & $\mathcal{F}_{\text{DW}}$ & $\gamma_d$ \textbf{(ns$^{-1}$)} & \textbf{Optical Rate Range (ns$^{-1}$)} & \textbf{References} \\
        \hline
        InGaAs QD         & 1.4  & 4    & 0.92 & 0.46 & $[1.46, 1.60]$ & \cite{doi:10.1126/sciadv.abm8171, PhysRevLett.123.167402} \\
        CsPbBr$_3$ QD     & 2.4  & 3.6  & 0.98 & 6.67 & $[3.01, 4.76]$ & \cite{doi:10.1126/science.aau7392, trouche2026opticalpropertiessinglecspbbr3} \\
        CdSe Colloidal QD & 2.2  & 3    & 0.98 & 9.35 & $[3.13\times 10^{-3}, 1.11]$ & \cite{10.1021/nl051027p, doi:10.1126/sciadv.abb1821} \\
        DBT Molecule      & 1.6  & 4.7  & 0.72 & 0.12 & $[0.23, 0.28]$ & \cite{schofield2021} \\
        Terrylene         & 2.1  & 4    & 0.54 & 0.16 & $[0.30, 0.34]$ & \cite{10.1063/5.0304253} \\
        DBATT Molecule    & 2.1  & 1.4  & 0.70 & 0.05 & $[0.10, 0.11]$ & \cite{10.1021/jp002863k, wrigge2008coherent, 10.1063/1.472270, Lettow07} \\
        NV Centre         & 1.95 & 4    & 0.03 & 0.04 & $[0.04, 0.14]$ & \cite{majumder2026quantumnetworksusingcolor, DOHERTY20131, PhysRevLett.100.077401} \\
        Si-V Centre       & 1.68 & 0.1  & 0.90 & 0.17 & $[0.25, 1.00]$ & \cite{Hepp_2014, majumder2026quantumnetworksusingcolor} \\
        Ge-V Centre       & 2.06 & 0.4  & 0.60 & 0.07 & $[0.17, 0.91]$ & \cite{majumder2026quantumnetworksusingcolor, https://doi.org/10.1002/qute.202300432} \\
        Sn-V Centre       & 2.0  & 1.8  & 0.57 & 0.02 & $[0.03, 0.12]$ & \cite{majumder2026quantumnetworksusingcolor, https://doi.org/10.1002/qute.202300432} \\
        T-centre          & 0.94 & 4.7  & 0.23 & $1.17\times 10^{-3}$ & $[1.06\times 10^{-3}, 0.02]$ & \cite{Higginbottom2022, inc2024distributedquantumcomputingsilicon} \\
        G-centre          & 0.98 & 10   & 0.40 & 0.22 & $[0.12, 0.22]$ & \cite{PhysRevLett.126.083602, Prabhu2023, khoury:tel-03979272} \\
        SiC Defect        & 1.4  & 4.3  & 0.09 & 0.08 & $[5.88\times 10^{-3}, 0.16]$ & \cite{Bader2024, castelletto2021silicon} \\
        hBN Monolayer     & 2.0  & 77   & 0.82 & 0.30 & $[0.76, 3.40]$ & \cite{Tran2016Quantum, Turunen2022Quantum, 10.1021/acs.nanolett.2c02163, 10.1021/acsphotonics.8b00127} \\
        TMD Monolayer     & 1.5  & 10   & 0.80 & 0.25 & $[0.03, 1.18]$ & \cite{https://doi.org/10.1002/adfm.202315936, Turunen2022Quantum, 10.1021/nl503799t} \\
        \hline\hline
    \end{tabular}
    }
    \caption{\justifying Summary of typical parameters governing the environmental interactions and emission dynamics for various solid-state platforms. Although exact values vary across specific samples and experimental implementations, these broadly representative parameters provide an indicative evaluation of the operational limits of distillable entanglement and single-photon indistinguishability depicted in the main text.}
    \label{tab:sps_platforms}
\end{table}

\begin{figure}[h!]
    \centering
    \includegraphics[width=0.7 
    \textwidth]{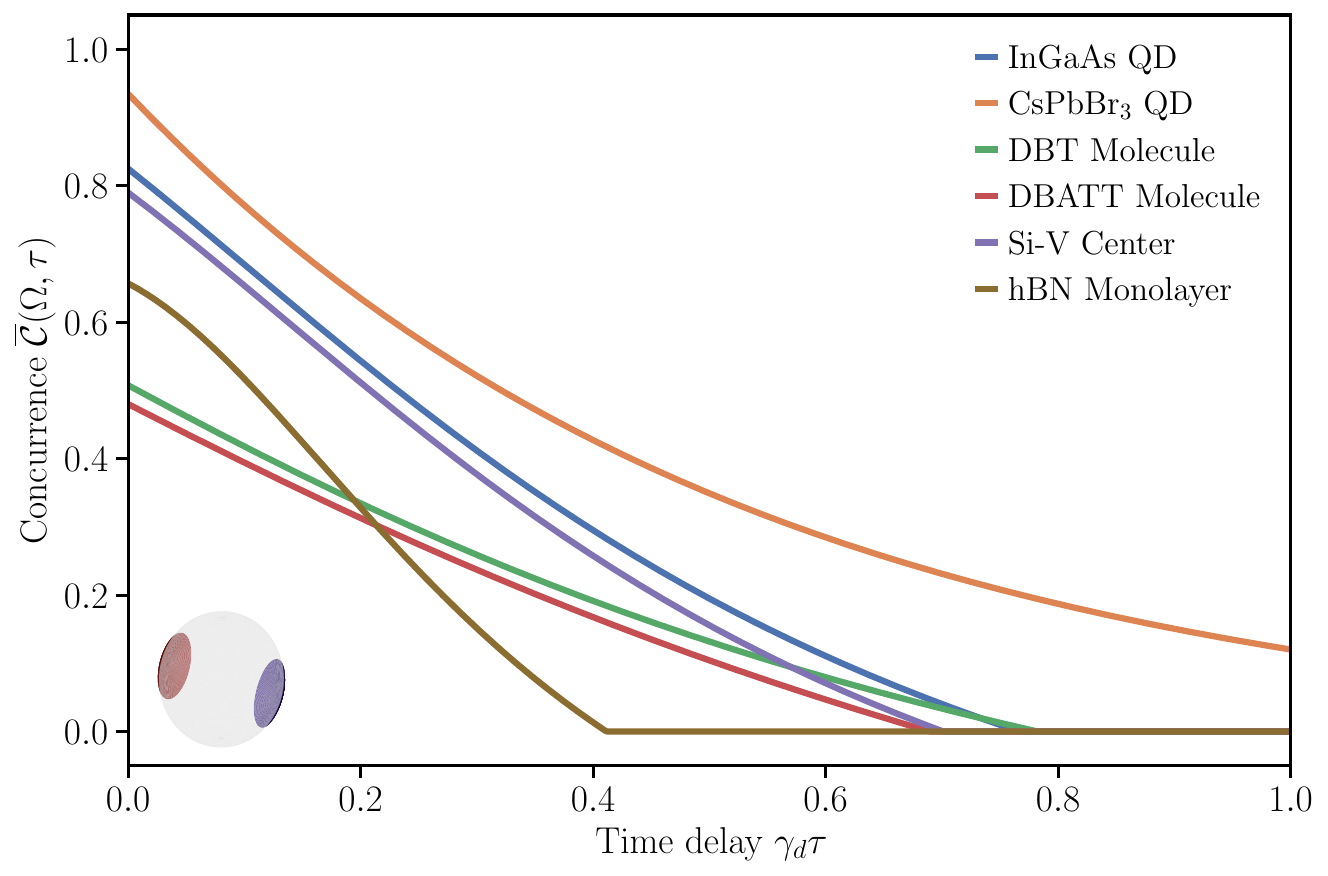}
    \caption{\justifying Polaron-induced suppression and temporal decay of instantaneous concurrence. The instantaneous two-photon concurrence $\overline{\mathcal{C}}(\Omega, \tau)$ is evaluated as a function of the dimensionless time delay $\tau\gamma_d$ for different condensed-matter platforms. }
    \label{fig:concurrence_decay}
\end{figure}

In the main paper, we compare the entanglement generation for platforms evolving at different timescales under the effect of different optical and dephasing rates.
Here, we investigate the promising candidates by evaluating their instantaneous concurrence $\overline{\mathcal{C}}(\Omega, \tau)$ against a dimensionless time axis, $\tau \gamma_d$, where we normalise the time delay by each platform's specific dephasing rate $\gamma_d$.
Fig.~S4 shows the entanglement starting from a suppressed initial value due to the polaron formation.
The distillable entanglement rate discussed in the main text is bounded from above by the logarithmic negativity $E_N$ and from below by the coherent information $E_I$, both of which are derived from the reconstructed density matrix under spatio-temporal integration, $\overline{\overline{\rho}}(\Omega, w)$.
Specifically, the upper limit is defined by the trace norm of the partial transpose with respect to one of the photon modes $A$, yielding $E_N = \log_2 ||\overline{\overline{\rho}}^{T_A}||$~\cite{Alshowkan:22,PhysRevA.65.032314,  PhysRevLett.84.1611}.
The lower limit is determined by the coherent information $E_I = \max\{I_{A \to B}, I_{B \to A}\}$, where $I_{A \to B} = H(\overline{\overline{\rho}}^B) - H(\overline{\overline{\rho}}^{AB})$ and $H$ denotes the base-2 von Neumann entropy~\cite{10.1098/rspa.2004.1372}.
Collecting photons over the entirety of the optical lifetime ($w \to \infty$) accumulates a large fraction of decohered photons, which degrades the gate-integrated concurrence, as well as the entanglement bounds.
We thus restrict the window to a small fraction of the coherence time, specifically $w = 0.1/\gamma_d$.
This choice of gate width ensures the time-integrated state still has high purity.
It also lets us isolate the degradation caused by spatial integration over the finite detection aperture $\Omega$.

Under these conditions, the distillable entanglement rates calculated for different platforms placed at quarter-wavelength separation shows to be very resilient to larger collection apertures.
The primary bottlenecks turn out to be the side-band emission and the phenomenological pure dephasing.
The photons emitted in the phonon sideband must therefore be removed via spectral filtering or narrow-band cavity coupling to isolate the coherent ZPL emission.
This is especially true for low $\mathcal{F}_{DW}$ condensed-matter platforms like NV Center whose distillable entanglement rate is practically zero.
Moreover, spectral filtering introduces a trade-off between indistinguishability and source efficiency \cite{iles2017phonon}.

Finally, to benchmark these solid-state platforms against standard parametric down-conversion (SPDC) sources in the main text, we evaluate the SPDC operational region constrained by the trade-off between photon purity and Poissonian multi-pair emission \cite{Mueller:24, doi:10.1126/sciadv.aaw8586}.
Their operating range is defined by the mean photon-pair generation probability per pulse $\mu$ and the excitation repetition rate \cite{Lim:08, Mueller:24}.
Suppressing multiple-pair emissions requires $\mu \approx 10^{-4}$ \cite{Mueller:24}, and at very low powers, a photon indistinguishability $\approx 99.7\%$ can be achieved \cite{Graffitti:18}, where indistinguishability is inferred from Hong-Ou-Mandel interference visibility by correcting for experimental parameters \cite{thomas2010application}.
Conversely, maximising the coincidence counts requires increasing the pump intensity.
For a mean pair rate $\mu \approx 0.18$, the interference visibility goes down to approximately $77\%$ \cite{doi:10.1126/sciadv.aaw8586}, while reaching $\mu \approx 0.25$ further reduces it to $50\%$ \cite{Lim:08}.
Furthermore, while state-of-the-art platforms allow for repetition rates in the GHz regime \cite{Morland:23, Mueller:24}, the required narrow-band filtering reduces the photon yield, keeping the distillable entanglement generation rate in SPDC below the theoretical limits of deterministic, cooperative solid-state emitters.

\section{Full state tomography setup }\label{app:interferometry} 
Subsequent emission of two photons along paths ($\boldsymbol{q}_A$ and $\boldsymbol{q}_B$) at times $t_1$ and $t_2$ is described by the pure state 
\begin{equation}
\begin{aligned}
    |\Psi\rangle &= \Big( |\alpha| a_{\boldsymbol{q}_A}^\dagger(t_1)a_{\boldsymbol{q}_A}^\dagger(t_2) + |\beta|e^{i\phi_\beta} a_{\boldsymbol{q}_A}^\dagger(t_1)a_{\boldsymbol{q}_B}^\dagger(t_2) \\
    &+ |\gamma|e^{i\phi_\gamma} a_{\boldsymbol{q}_B}^\dagger(t_1)a_{\boldsymbol{q}_A}^\dagger(t_2) + |\delta|e^{i\phi_\delta} a_{\boldsymbol{q}_B}^\dagger(t_1)a_{\boldsymbol{q}_B}^\dagger(t_2) \Big) |0\rangle.
\end{aligned}
\end{equation}
Due to the normalisation ($|\alpha|^2 + |\beta|^2 + |\gamma|^2 + |\delta|^2 = 1$) and a global phase, this idealised pure state is entirely defined by just 6 independent real parameters. 
However, solid-state emitters interact with their local environment which results in the creation of a mixed state which is described by a general $4 \times 4$ density matrix $\rho_{(\boldsymbol{q}_\mu, \boldsymbol{q}_\nu), (\boldsymbol{q}_{\mu'}, \boldsymbol{q}_{\nu'})}(t_{1}, t_{2})$ spanned by the photon detection directions and their arrival times. 
Reconstruction of a mixed state represented by this density matrix then requires 15 independent real parameters. 
In this section, we detail how to extract all 15 parameters by performing full quantum state tomography on the emitted two-photon state. 
\begin{figure}[h]
    \centering
    \includegraphics[width=0.8\textwidth]{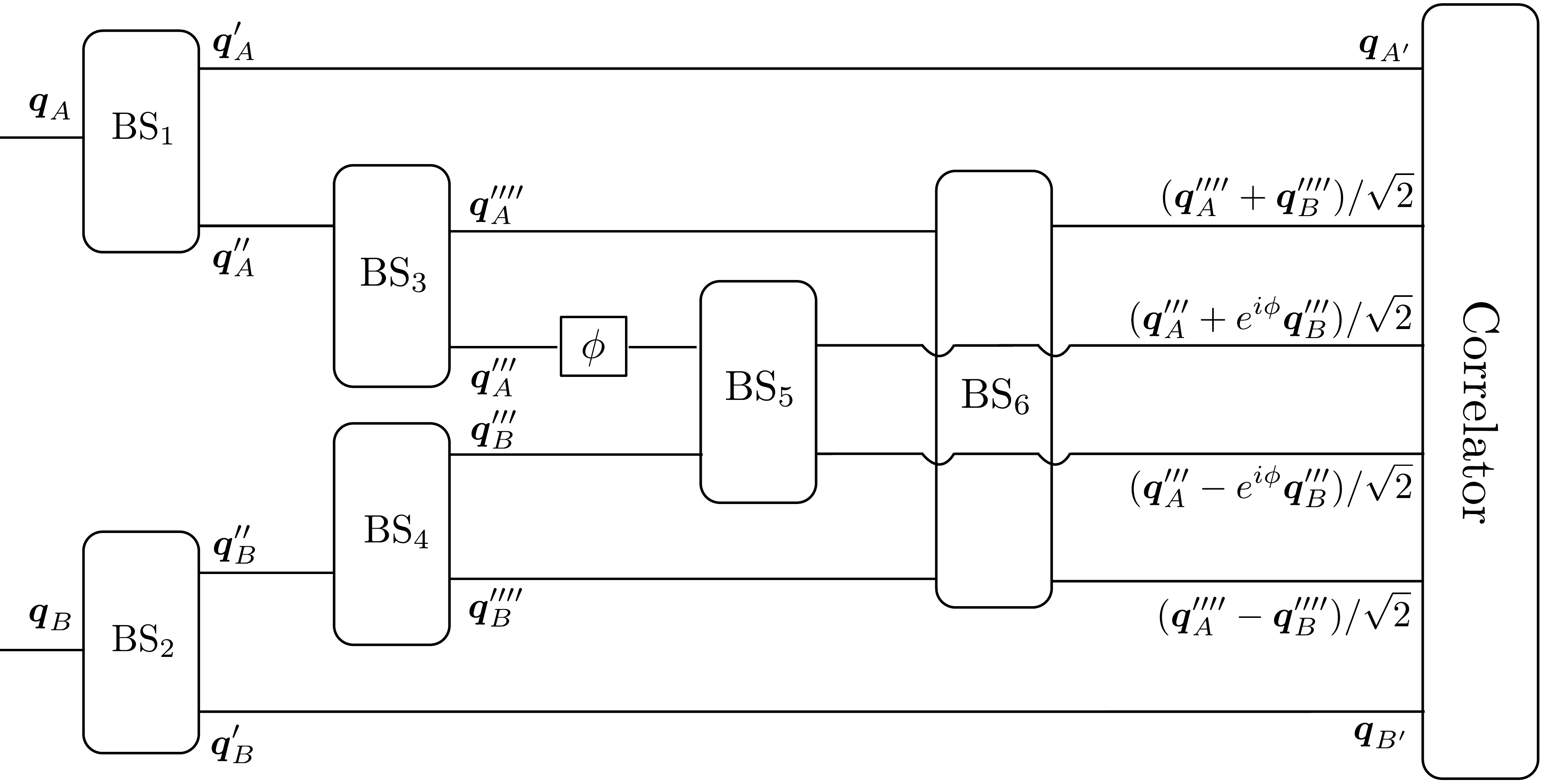}
    \caption{\justifying A schematic of the state tomography setup to measure all 15 real and imaginary elements of the density matrix spanning all the Pauli bases.}
    \label{fig:tomography}
\end{figure}
Using the network shown in Fig.~\ref{fig:tomography}, we demonstrate how the required diagonal populations and off-diagonal coherences are derived from specific two-photon coincidence measurements spanning the Pauli bases ($\sigma_x, \sigma_y$, and $\sigma_z$).

To extract the diagonal elements of the density matrix, which correspond to the populations ($|\alpha|^2, |\beta|^2, |\gamma|^2, |\delta|^2$), we must measure the photons without allowing paths $\boldsymbol{q}_A$ and $\boldsymbol{q}_B$ to interfere. Looking at the circuit in Fig.~\ref{fig:tomography}, this is achieved by using the direct paths $c_A$ and $c_B$, which do not involve the beam splitters $\text{BS}_3$ and $\text{BS}_4$. 
Because $\text{BS}_1$ and $\text{BS}_2$ are 50:50 beam splitters, the field operators at the correlator for these paths are simply scaled by $1/\sqrt{2}$
\begin{equation}
    c_{A}(t) = \frac{1}{\sqrt{2}}a_{\boldsymbol{q}'_A}(t), \quad c_{B}(t) = \frac{1}{\sqrt{2}}a_{\boldsymbol{q}'_B}(t).
\end{equation}
By applying these detection operators to the two-photon state $\rho$ at the early ($t_1$) and late ($t_2$) times, we project the bipartite state onto the four distinct spatial and temporal orderings. The resulting photon coincidence measurements, $G^{(2)}$, between these paths yield the diagonal elements of the density matrix
\begin{align}
    G_{c_A, c_A}^{(2)} &= \frac{1}{4}|\alpha|^2 \equiv \frac{1}{4}\rho_{00}, \\
    G_{c_A, c_B}^{(2)} &= \frac{1}{4}|\beta|^2 \equiv \frac{1}{4}\rho_{11}, \\
    G_{c_B, c_A}^{(2)} &= \frac{1}{4}|\gamma|^2 \equiv \frac{1}{4}\rho_{22}, \\
    G_{c_B, c_B}^{(2)} &= \frac{1}{4}|\delta|^2 \equiv \frac{1}{4}\rho_{33}.
\end{align}
To extract the off-diagonal elements, we correlate a photon detected in the direct paths ($c_A$, $c_B$) with a photon detected in the superpositions of paths. 
Based on the cascaded circuit in Fig.~\ref{fig:tomography}, the field operators for the superpositions at the outputs of $\text{BS}_6$ and $\text{BS}_5$ are scaled by a factor of $1/(2\sqrt{2})$ (due to transmission through three 50:50 beam splitters), giving
\begin{align}
    x_{\pm}(t) &= \frac{1}{2\sqrt{2}}\left(a_{\boldsymbol{q}'''_A}(t) \pm a_{\boldsymbol{q}'''_B}(t)\right), \\
    y_{\pm}(t) &= \frac{1}{2\sqrt{2}}\left(a_{\boldsymbol{q}'''_A}(t) \pm i a_{\boldsymbol{q}'''_B}(t)\right),
\end{align}
where the $y_{\pm}$ operators correspond to the paths emerging from $\text{BS}_5$ after the static phase shift $\phi = \pi/2$.

By requiring either the early ($t_1$) or late ($t_2$) photon to be detected in a direct path, we correlate it with the second photon, post-selecting the clicks at the detector outputs of the spatial superposition paths ($x_{\pm}$, $y_{\pm}$). 
We then calculate the difference between the coincidence events at the output ports of the positive and negative superpositions ($x_{\pm}$, $y_{\pm}$), which gives the real and imaginary components of the corresponding density matrix element.

For the coherence term $\rho_{01}$, we post-select the events where the detector along path $c_A$ clicks first (at time $t_1$) and correlate it with the late photon in the superposition paths $x_{\pm}$ and $y_{\pm}$. Projecting the initial state onto these detection operators directly yields a coincidence 
\begin{equation}
    G_{c_A, x\pm}^{(2)} = \frac{1}{16} \left[ |\alpha|^2 + |\beta|^2 \pm 2|\alpha||\beta|\cos\phi_\beta \right].
\end{equation}
Taking the difference between the positive and negative outputs cancels the population terms, isolating the real component. Correlating with the $y_{\pm}$ outputs similarly isolates the imaginary component 
\begin{align}
    \frac{1}{4}\text{Re}[\rho_{01}] &= G_{c_A, x+}^{(2)} - G_{c_A, x-}^{(2)}, \\
    \frac{1}{4}\text{Im}[\rho_{01}] &= G_{c_A, y+}^{(2)} - G_{c_A, y-}^{(2)}.
\end{align}
The remaining coherences terms are extracted by following this same procedure.
We alternate which photodetector should receive the first photon (early versus late) and which path it is detected in ($c_A$ versus $c_B$).
In all cases, the real component is extracted from the difference of the $x_{\pm}$ coincidences, and the imaginary component from that of the $y_{\pm}$. 
Specifically, inverting the temporal order by post-selecting \textit{late} photons (time $t_2$) along the path $c_A$ and measuring the \textit{early} photon in the superpositions yields $\rho_{02}$. 
Anchoring the \textit{late} photon to the alternate path $c_B$ evaluates $\rho_{13}$, while anchoring the \textit{early} photon to $c_B$ evaluates $\rho_{23}$. The conjugate elements ($\rho_{10}, \rho_{20}, \rho_{31}, \rho_{32}$) are obtained directly via complex conjugation.

Finally, the remaining off-diagonal elements $\rho_{12}$ ($\rho_{21}$) and $\rho_{03}$ ($\rho_{30}$) represent the coherences between two-photon events in which both photons change paths (early in $\boldsymbol{q}_A$ and late in $\boldsymbol{q}_B$ versus early in $\boldsymbol{q}_B$ and late in $\boldsymbol{q}_A$ for $\rho_{12}$, and both in $\boldsymbol{q}_A$ versus both in $\boldsymbol{q}_B$ for $\rho_{03}$). Because neither photon is localised to a single spatial path, both coherences must be evaluated entirely across the mixed outputs $x_{\pm}$ and $y_{\pm}$ defined above. 
Applying the $x_+$ operator to both the early and late photons ($x_+(t_1)$ and $x_+(t_2)$) projects the state such that the $\beta$ and $\gamma$ amplitude terms (as well as $\alpha$ and $\delta$) carry the same sign, yielding constructive interference terms $+\frac{1}{32} |\beta||\gamma| \cos(\phi_\beta - \phi_\gamma)$ and $+\frac{1}{32}|\alpha||\delta|\cos\phi_\delta$ in $G_{x+, x+}^{(2)}$. 
Conversely, if the late photon is detected at the $x_-$ port, the $x_-(t_2)$ operator introduces a negative sign to the $\boldsymbol{q}_B$ components, yielding $-\frac{1}{32} |\beta||\gamma| \cos(\phi_\beta - \phi_\gamma)$ and $-\frac{1}{32}|\alpha||\delta|\cos\phi_\delta$ in $G_{x+, x-}^{(2)}$.

Coincidences across identical ports ($x_+, x_+$ or $x_-, x_-$) thus produce constructive interference, while coincidences across different ports ($x_+, x_-$ or $x_-, x_+$) produce destructive interference. Adding the identical-port coincidences and subtracting the different-port coincidences cancels the population terms and coherences, leaving $\frac{1}{8}(\text{Re}[\rho_{12}] + \text{Re}[\rho_{03}])$. Performing the analogous combination on the $\text{BS}_5$ ($y_{\pm}$) outputs gives $\frac{1}{8}(\text{Re}[\rho_{12}] - \text{Re}[\rho_{03}])$, because the $\pm i$ factors flip the sign of the $\rho_{03}$ interference term while preserving that of $\rho_{12}$. Adding and subtracting the $x$ and $y$ combinations isolates both real components:
\begin{align}
    \text{Re}[\rho_{12}] &= 4 \Big[ \left( G_{x+, x+}^{(2)} + G_{x-, x-}^{(2)} - G_{x+, x-}^{(2)} - G_{x-, x+}^{(2)} \right) + \left( G_{y+, y+}^{(2)} + G_{y-, y-}^{(2)} - G_{y+, y-}^{(2)} - G_{y-, y+}^{(2)} \right) \Big], \\
    \text{Re}[\rho_{03}] &= 4 \Big[ \left( G_{x+, x+}^{(2)} + G_{x-, x-}^{(2)} - G_{x+, x-}^{(2)} - G_{x-, x+}^{(2)} \right) - \left( G_{y+, y+}^{(2)} + G_{y-, y-}^{(2)} - G_{y+, y-}^{(2)} - G_{y-, y+}^{(2)} \right) \Big].
\end{align}

To extract the imaginary components of these coherences, we cross-correlate detections between the two beam splitters (one photon at $x_{\pm}$, the other at $y_{\pm}$). The $y_{\pm}$ operators introduce factors of $\pm i$ to the $\boldsymbol{q}_B$ components during projection, transforming the cosine interference terms into sines: the $(y_\pm, x_\pm)$ combination yields $\frac{1}{8}(\text{Im}[\rho_{03}] + \text{Im}[\rho_{12}])$, whereas the $(x_\pm, y_\pm)$ combination yields $\frac{1}{8}(\text{Im}[\rho_{03}] - \text{Im}[\rho_{12}])$. Subtracting and adding these two combinations isolates the final two independent parameters of the density matrix:
\begin{align}
    \text{Im}[\rho_{12}] &= 4 \Big[ \left( G_{y+, x+}^{(2)} + G_{y-, x-}^{(2)} - G_{y+, x-}^{(2)} - G_{y-, x+}^{(2)} \right) - \left( G_{x+, y+}^{(2)} + G_{x-, y-}^{(2)} - G_{x+, y-}^{(2)} - G_{x-, y+}^{(2)} \right) \Big], \\
    \text{Im}[\rho_{03}] &= 4 \Big[ \left( G_{y+, x+}^{(2)} + G_{y-, x-}^{(2)} - G_{y+, x-}^{(2)} - G_{y-, x+}^{(2)} \right) + \left( G_{x+, y+}^{(2)} + G_{x-, y-}^{(2)} - G_{x+, y-}^{(2)} - G_{x-, y+}^{(2)} \right) \Big].
\end{align}


\bibliographystyle{apsrev4-2}
\bibliography{sup_reference}